\documentclass[aps,pre,reprint,superscriptaddress,amsmath,amssymb,longbibliography,floatfix]{revtex4-2}
\ifdefined\pdfminorversion\pdfminorversion=7\relax\fi
\usepackage{graphicx,bm}
\usepackage{tikz}
\usetikzlibrary{arrows.meta,positioning}
\usepackage{microtype}
\AtBeginDocument{%
  \setlength{\textfloatsep}{8pt plus 2pt minus 2pt}%
  \setlength{\dbltextfloatsep}{8pt plus 2pt minus 2pt}}
\graphicspath{{figures/}}
\usepackage{xcolor}
\definecolor{linkblue}{RGB}{20,70,145}
\usepackage[colorlinks=true,linkcolor=linkblue,citecolor=linkblue,urlcolor=linkblue]{hyperref}

\usepackage{chapterbib}
\newcommand{\CombinedEdition}{}
\makeatletter
\let\write@bibliographystyle\@bibdataout@rev
\let\auto@bib\@empty
\let\auto@bib@innerbib\@empty
\makeatother

\begin{document}
% Give main.aux a consistent \bibdata/\bibstyle/\citation record so that a
% top-level `bibtex main` run (attempted by some submission pipelines)
% succeeds with at most harmless warnings; the chapterbib units keep their
% own per-part aux/bbl files untouched.
\makeatletter
\immediate\write\@auxout{\string\citation{REVTEX42Control}}%
\immediate\write\@auxout{\string\bibstyle{apsrev4-2}}%
\immediate\write\@auxout{\string\bibdata{references}}%
\makeatother
\ifdefined\CombinedEdition\else
\documentclass[aps,pre,reprint,superscriptaddress,amsmath,amssymb,longbibliography,floatfix]{revtex4-2}
\ifdefined\pdfminorversion\pdfminorversion=7\relax\fi
\usepackage{graphicx,bm}
\usepackage{microtype}
\AtBeginDocument{%
  \setlength{\textfloatsep}{8pt plus 2pt minus 2pt}%
  \setlength{\dbltextfloatsep}{8pt plus 2pt minus 2pt}}
\graphicspath{{figures/}}
\usepackage{xcolor}
\definecolor{linkblue}{RGB}{20,70,145}
\usepackage[colorlinks=true,linkcolor=linkblue,citecolor=linkblue,urlcolor=linkblue]{hyperref}
\def\ArticleOnly{1}
\begin{document}
\fi

\title{Reorganization of eigen microstate spectral weights near phase transitions}

\author{Jiashun Ji}
\affiliation{%
 College of Sciences, Xi'an University of Science and Technology, Xi'an 710054, China
}%
\author{Wei Liu}
 \email[Contact author: ]{weiliu@xust.edu.cn}
 \affiliation{%
 College of Sciences, Xi'an University of Science and Technology, Xi'an 710054, China
}%

\author{Fangfang Wang}
\affiliation{
 School of Systems Science, Beijing Normal University, Beijing 100875, China
}
\author{Kai Qi}
\affiliation{2020 X-Lab, Shanghai Institute of Microsystems and Information Technology, Chinese Academy of Sciences, Shanghai 200050, China} 
\author{Zengru Di}
\affiliation{
 School of Systems Science, Beijing Normal University, Beijing 100875, China
}%

\begin{abstract}
Eigen-microstate studies of phase transitions have focused on spectral-weight condensation into the leading mode; how the subleading modes reorganize, and what that reorganization reveals about fluctuations, remains less explored. We study this question in the square-lattice and random-regular-network Ising models and in the two-dimensional eight-state Potts model, measuring spectral change between adjacent temperatures by the Wasserstein distance and resolving it into rank-resolved gains and losses. A magnetization-preserving spatial randomization leaves the leading weight nearly unchanged but reorganizes the subleading weights, showing that spatial-correlation information resides in the subleading sector. At the response maximum, positive increments concentrate among the largest subleading weights on the square lattice, follow the initial weight proportions on random regular networks, and shift from the front ranks toward the spectral tail across the first-order Potts transition. Gains and losses within the subleading spectrum begin to coexist persistently at an onset temperature $T_\times$; its separation from the maximum-response temperature $T_W$ shrinks with system size in square-lattice Ising, whereas the two markers fall within the same narrow transition region in eight-state Potts. In zero-field square-lattice Ising, the Wasserstein response is tied to the specific heat through the covariance between squared magnetization and energy.

\end{abstract}
\maketitle
\raggedbottom

\section{Introduction}
Phase transitions are qualitative changes in the collective behavior of many-body systems, linking microscopic correlations to macroscopic order. Exact solutions of classical spin models provided foundational results for understanding continuous and first-order transitions~\cite{Onsager1944,Yang1952,Baxter1973,Wu1982} and established connections between spin correlation functions and critical scaling~\cite{Wu1976corr}. Finite-size scaling clarified the role of system size~\cite{FisherBarber1972,Challa1986,Binder1987}, while studies of complex networks revealed how connectivity shapes collective transitions~\cite{Dorogovtsev2002,Dorogovtsev2008}. Beyond conventional transition descriptions, microcanonical inflection-point analysis has identified additional transition signals through features of the entropy and its derivatives, including higher-order signals in Ising and Potts models~\cite{Schnabel2011,QiBachmann2018,SitarachuBachmann2022,LiuPotts2025}. One example is a dependent third-order transition in the paramagnetic phase of the two-dimensional Ising model, which precedes the principal transition upon cooling~\cite{SitarachuBachmann2022}. These findings point to a broader question: how are microscopic fluctuations organized and redistributed as a system approaches a phase transition? Conventional thermodynamic descriptors, such as order parameters and response functions, provide essential measures of macroscopic behavior, but they offer only a partial view of the underlying organization of microscopic fluctuations. A more detailed characterization of the collective organization of microscopic configurations is therefore needed to complement conventional thermodynamic descriptions and to clarify how microscopic fluctuations evolve near phase transitions.

Spectral methods meet this need by working with configurations directly. Principal component analysis (PCA) extracts directions of large variance from unlabeled configurations~\cite{Carleo2019,JolliffeCadima2016}; for classical spins, a few such directions already reveal magnetization, spatial ordering, and the distinction between phases without a prescribed order parameter~\cite{Wang2016,Hu2017,WangZhai2017,Wetzel2017}, and variants using PCA entropy, uncentered PCA, or covariance spectra under coarse graining extend this idea~\cite{Panda2023,Muzzi2024,Imura2014,BraddeBialek2017}. The eigen microstate approach (EMA) gives this spectral description a definite physical meaning: it constructs eigen microstates from the correlation matrix of a statistical ensemble, building on earlier principal-fluctuation-mode analysis and finite-size scaling near the critical point of the two-dimensional Ising model~\cite{LiChen2016}, and defines condensation as a normalized weight approaching a nonzero limit as the number of sampled configurations tends to infinity~\cite{Hu2019}. The approach has since been applied to collective behavior in complex systems, the quantum Rabi model, sandpile self-organized criticality, and Kuramoto synchronization~\cite{Sun2021,HuRabi2023,ZhangSOC2024,WangKuramoto2025}, a renormalization-group theory of eigen microstates has been developed~\cite{Liu2022}, and finite-size scaling has been extended from eigenvalues to the spatial structure and correlation functions of eigen microstates~\cite{Hu2026}. These studies characterize phase transitions through condensation of the leading weight and the largest few eigenvalues.

Beyond condensation of the leading weight, the collective behavior of the subleading spectrum remains less explored. Liu et al.~\cite{Liu2026SubleadingSpectrum} recently identified spectral banding in the subleading spectrum of the square-lattice Ising model and compared scale-dependent spectral reconstruction in the Ising and four- and eight-state Potts models. Here we focus on how the subleading modes share weight as the leading weight decreases near a transition. Normalization fixes their net gain~\cite{Aitchison1982} but not its distribution, and the subleading weights may grow in their initial proportions or concentrate at particular ranks. A further question is whether sustained losses at some subleading ranks accompany gains at others, marking the onset of competition within the subleading spectrum. We address these questions by comparing adjacent-temperature spectra for the Ising model on square lattices and random regular networks and for the square-lattice eight-state Potts model. A magnetization-preserving spatial randomization tests which weights respond to the arrangement of spins. We measure the rate of spectral change using the Wasserstein distance~\cite{Vallander1974,PanaretosZemel2019} and resolve the change into gains and losses by rank. For the two square-lattice models, we examine how the separation between the strongest spectral response and the onset of subleading competition varies with system size.

%We build on the eigen microstate description to ask how the subleading modes share weight as the leading weight decreases near a transition. Normalization fixes their net gain~\cite{Aitchison1982}, but not its distribution: do the subleading weights grow in their initial proportions, or do particular ranks gain preferentially? A second question concerns the direction of change: when do sustained losses at some subleading ranks accompany gains at others, marking the onset of competition? We compare adjacent-temperature spectra for the Ising model on square lattices and random regular networks and for the square-lattice eight-state Potts model. A magnetization-preserving spatial randomization tests which weights respond to the arrangement of spins. We measure the rate of spectral change using the Wasserstein distance~\cite{Vallander1974,PanaretosZemel2019} and resolve that change into gains and losses by rank. For the two square-lattice models, we then examine how the separation between the strongest spectral response and the onset of subleading competition varies with system size.

The remainder of this paper is organized as follows. Section II introduces the models, numerical sampling, and eigen microstate representation. Section III analyzes the temperature dependence of spectral weights and the composition of their increments. Section IV discusses the physical implications and scope of the results, and Sec. V presents the conclusions.

\section{Models and eigen microstate representation}
This section introduces the spin models and numerical simulations. Eigen microstate decomposition represents configuration fluctuations at each temperature in terms of orthogonal modes and their spectral weights.

\subsection{Spin models and Monte Carlo simulations}
We consider the ferromagnetic Ising and eight-state Potts models on a two-dimensional square lattice, with Hamiltonians
\begin{equation}\label{eq:ising_h}
 \mathcal H_{\mathrm I}=-J\sum_{\langle i,j\rangle}s_i s_j,
 \qquad s_i=\pm1,
\end{equation}
\begin{equation}\label{eq:potts_h}
 \mathcal H_{\mathrm P}=-J\sum_{\langle i,j\rangle}\delta_{s_i,s_j},
 \qquad s_i\in\{1,\ldots,q\}.
\end{equation}
Here, $J>0$ is the ferromagnetic coupling and $\delta_{s_i,s_j}$ is the Kronecker delta. We set $q=8$. Both models use periodic boundary conditions on lattices containing $N=L^2$ sites, each with four nearest neighbors. The notation $\langle i,j\rangle$ denotes nearest-neighbor pairs, with each pair counted once. Throughout, $J=k_{\mathrm B}=1$.

Monte Carlo simulations combine parallel tempering~\cite{HukushimaNemoto1996,EarlDeem2005} with Glauber single-spin updates~\cite{Glauber1963}. Configurations are updated within each temperature replica, and exchanges between adjacent-temperature replicas are attempted. After discarding the equilibration stage, configurations are recorded at fixed intervals to obtain $M$ samples at each temperature. System sizes, temperature grids, and equilibration parameters are given in Appendix~\ref{app:param}.

\subsection{Eigen microstates and spectral weights}
For the Ising model, the $\alpha$th sampled configuration at temperature $T$ is represented by the column vector below. Examples of ensemble-matrix constructions for other models are given in Sec.~III of the Supplemental Material~\cite{SupplementalMaterial}.
\begin{equation}\label{eq:configuration}
 \begin{aligned}
 \boldsymbol{s}^{(\alpha)}(T)
 &=\bigl(s_1^{(\alpha)}(T),\ldots,s_N^{(\alpha)}(T)\bigr)^{\mathsf T},\\
 &\hspace{4em}\alpha=1,\ldots,M.
 \end{aligned}
\end{equation}
Here, $s_i^{(\alpha)}(T)$ is the state variable at site $i$ in sample $\alpha$. Arranging the $M$ configurations as columns gives the $N\times M$ microstate matrix
\begin{equation}\label{eq:sample_matrix}
 S(T)=\begin{pmatrix}
 s_1^{(1)} & s_1^{(2)} & \cdots & s_1^{(M)}\\
 s_2^{(1)} & s_2^{(2)} & \cdots & s_2^{(M)}\\
 \vdots & \vdots & \ddots & \vdots\\
 s_N^{(1)} & s_N^{(2)} & \cdots & s_N^{(M)}
 \end{pmatrix}.
\end{equation}
Each column represents a complete configuration, whereas each row contains the values at one site across the samples. The sample mean at site $i$ is
\begin{equation}\label{eq:site_mean}
 \bar s_i(T)=\frac1M\sum_{\beta=1}^{M}s_i^{(\beta)}(T).
\end{equation}
Subtracting this mean at each site gives the fluctuation matrix
\begin{equation}\label{eq:centered}
 X_{i\alpha}(T)=s_i^{(\alpha)}(T)-\bar s_i(T).
\end{equation}
The singular value decomposition of the centered configuration matrix is
\begin{equation}\label{eq:svd}
 X(T)=U(T)\Sigma(T)V^{\mathsf T}(T).
\end{equation}
The spectrum contains $R=\min(N,M)$ singular values, ordered as $\sigma_1(T)\ge\cdots\ge\sigma_R(T)\ge0$. The left singular vector associated with the $k$th singular value,
\begin{equation}\label{eq:mode}
 \boldsymbol u_k(T)=U_{:,k}(T)
\end{equation}
is the $k$th spatial eigen microstate; its components specify the spatial distribution of that mode. The corresponding right singular vector lies in sample space. Its $\alpha$th component, multiplied by $\sigma_k(T)$, gives the projection of sample $\alpha$ onto the mode.

We define the matrix
\begin{equation}\label{eq:correlation_matrix}
 C(T)=X(T)X^{\mathsf T}(T).
\end{equation}
This matrix is proportional to the sample covariance matrix of the centered configurations. Substituting Eq.~\eqref{eq:svd} yields
\begin{equation}\label{eq:correlation_svd}
 C(T)=U(T)\Sigma(T)\Sigma^{\mathsf T}(T)U^{\mathsf T}(T).
\end{equation}
Thus, $\boldsymbol u_k(T)$ is also an eigenvector of $C(T)$, with eigenvalue
\begin{equation}\label{eq:eigenvalue}
 \lambda_k(T)=\sigma_k^2(T).
\end{equation}
To quantify the relative contribution of each orthogonal mode to the total fluctuation variance, we define the normalized spectral weight
\begin{equation}\label{eq:weight}
 w_k(T)=\frac{\lambda_k(T)}{\displaystyle\sum_{j=1}^{R}\lambda_j(T)}
 =\frac{\sigma_k^2(T)}{\displaystyle\sum_{j=1}^{R}\sigma_j^2(T)}.
\end{equation}
The weights satisfy
\begin{equation}\label{eq:weight_constraints}
 \begin{gathered}
 w_1(T)\ge w_2(T)\ge\cdots\ge w_R(T)\ge0,\\
 \sum_{k=1}^{R}w_k(T)=1.
 \end{gathered}
\end{equation}
At each temperature, we analyze the full normalized spectrum $\{w_k(T)\}_{k=1}^{R}$. The weight $w_1(T)$ is the leading weight, and the weights with $k\ge2$ form the subleading spectrum.

\section{Analysis}
\subsection{Sensitivity of the leading weight to spatial structure}
Eigen microstate studies have shown that the leading weight $w_1$ characterizes ordering in the ferromagnetic Ising model and can identify the transition region~\cite{Hu2019}. We test whether $w_1$ is sensitive to spatial spin correlations when the magnetization of each configuration is held fixed.

To test its sensitivity to spatial arrangements, we construct an ensemble by independently randomizing each configuration. Preserving selected statistics while randomizing other structure is the principle of constrained randomization used in surrogate-data tests~\cite{Theiler1992,SchreiberSchmitz2000}. We apply this principle to spatial spin arrangements: at each temperature $T$, an independent site permutation is applied to every column of the sampling matrix $S(T)$:
\begin{equation}\label{eq:shuffle}
 \widetilde{\boldsymbol{s}}^{(\alpha)}(T)
 =P^{(\alpha)}\boldsymbol{s}^{(\alpha)}(T),
 \qquad \alpha=1,\ldots,M.
\end{equation}
Here, $P^{(\alpha)}$ is the random permutation matrix for configuration $\alpha$. This operation changes only the locations of spins and preserves the numbers of positive and negative spins in each configuration. The magnetization of every configuration is therefore unchanged:
\begin{equation}\label{eq:magnetization}
 \begin{aligned}
 \widetilde m^{(\alpha)}(T)
 &=\frac1N\sum_{i=1}^{N}\widetilde s_i^{(\alpha)}(T)\\
 &=\frac1N\sum_{i=1}^{N}s_i^{(\alpha)}(T)=m^{(\alpha)}(T).
 \end{aligned}
\end{equation}
Consequently, all statistics depending solely on the sampled magnetization sequence remain identical, including the mean absolute magnetization $\langle|m|\rangle$, the susceptibility based on absolute magnetization $\chi_{|m|}$, and the Binder cumulant $U_4$~\cite{Binder1981}. The nearest-neighbor bonds of the lattice are also unchanged, but the spins occupying their endpoints are reassigned, generally changing local spin correlations and interaction energies. The randomized configurations therefore constitute a control ensemble that preserves configuration-wise magnetization while altering spatial arrangements, rather than another equilibrium sample of the original Ising model at that temperature.

Applying the centering, singular value decomposition, and weight normalization described in Sec. II separately to $S(T)$ and $\widetilde S(T)$ yields two descending sequences of spectral weights:
\begin{equation}\label{eq:paired_spectra}
 \{w_k(T)\}_{k=1}^{R},\qquad
 \{\widetilde w_k(T)\}_{k=1}^{R}.
\end{equation}
Comparison of these spectra tests how the leading weight and subleading weights at different ranks respond to the same spatial randomization under identical magnetization statistics.

We quantify the change in local correlations using the nearest-neighbor two-point spin correlation
\begin{equation}\label{eq:nearest_neighbor}
 C_{\mathrm{nn}}(T)=\frac1{|\mathcal E|}
 \sum_{(i,j)\in\mathcal E}\langle s_i s_j\rangle_T.
\end{equation}
Here, $\mathcal E$ is the set of nearest-neighbor bonds of the square lattice, $|\mathcal E|=2N$, and angular brackets denote an average over sampled configurations at temperature $T$. Parallel and antiparallel Ising spins contribute $+1$ and $-1$, respectively, so $C_{\mathrm{nn}}$ measures nearest-neighbor alignment.

\begin{figure}[tb]\centering
\includegraphics[width=\linewidth]{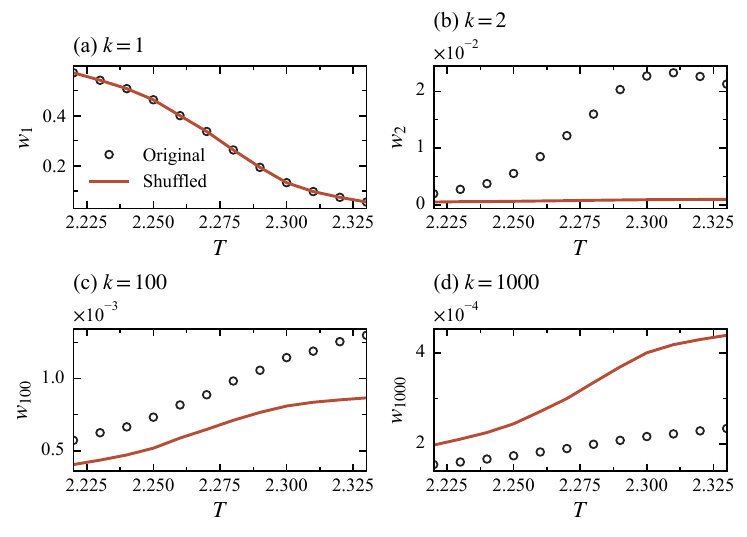}
\caption{Ising spectral weights before and after spatial randomization ($L=100$, 2000 configurations per temperature). Panels (a)--(d) show $w_1$, $w_2$, $w_{100}$, and $w_{1000}$, respectively. Open symbols and red lines denote the original and randomized weights.}\label{fig:ctrl}
\end{figure}

Figures~\ref{fig:ctrl}(a)--(d) compare $w_1$, $w_2$, $w_{100}$, and $w_{1000}$ between the original and randomized ensembles. The two $w_1$ curves nearly coincide, whereas the other three weights change markedly. For the control sample at $L=100$ and $T=2.27$, the nearest-neighbor correlation decreases from $0.709130$ to $0.336977\pm0.000118$, where the uncertainty is the standard deviation across five independent randomizations; $w_1$ changes only from $0.337237$ to approximately $0.337247$. This weak response of the leading weight to magnetization-preserving randomization is consistent with results linking $w_1$ to collective magnetization fluctuations and using its critical behavior to study phase transitions~\cite{Hu2019}. In contrast, $w_2$ decreases from $0.01221$ to approximately $0.000766$, $w_{100}$ changes substantially, and $w_{1000}$ increases from $0.000190$ to approximately $0.000300$. Thus, the leading weight effectively characterizes collective magnetization fluctuations, while the subleading weights further reveal spectral reorganization associated with changes in spatial correlations.

\subsection{Spectral distributions and their temperature response}\label{sec:response}
Hereafter, the spectrum denotes the descending sequence of normalized eigen microstate weights. At fixed temperature, we regard each $w_k(T)$ as a value on the weight axis and assign it equal probability $1/R$, thereby defining an empirical distribution. Its density has the Dirac delta representation
\begin{equation}\label{eq:empirical}
 \rho_T(w)=\frac1R\sum_{k=1}^{R}\delta\!\left(w-w_k(T)\right).
\end{equation}
This empirical spectral density consists of discrete point masses, rather than a smooth continuous function. The probability assigned to an interval $I$ on the weight axis is
\begin{equation}\label{eq:empirical_interval}
 P_T(I)=\frac1R\sum_{k=1}^{R}\mathbf 1_I\!\left(w_k(T)\right),
\end{equation}
where $\mathbf 1_I(w)$ equals 1 for $w\in I$ and 0 otherwise. Thus, $P_T(I)$ is the fraction of weights whose values lie in $I$, not the sum of those weights.

\begin{figure*}[!t]\centering
\includegraphics[width=\textwidth]{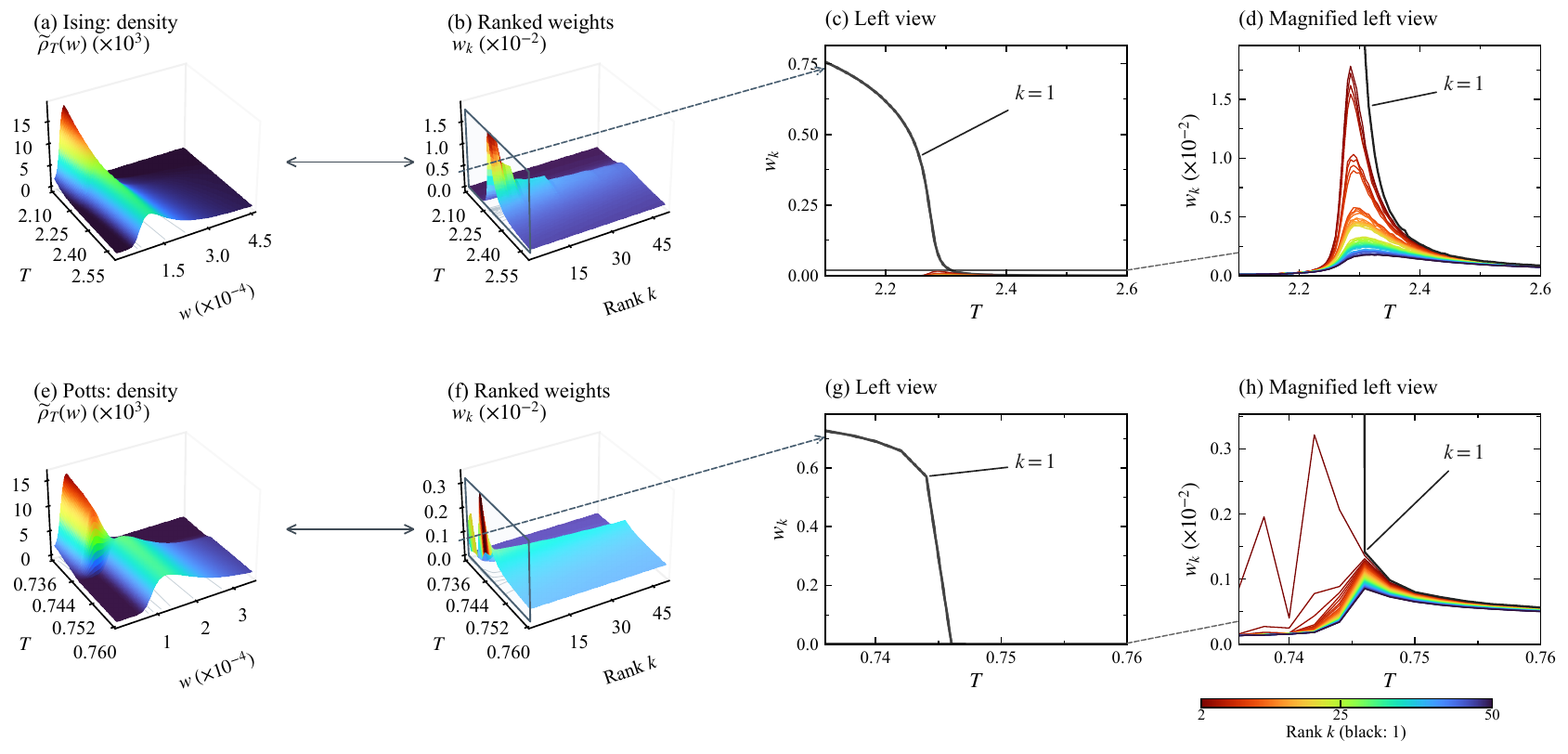}
\caption{Temperature evolution of square-lattice spectral weights ($L=256$). The upper and lower rows show the Ising and eight-state Potts models, respectively. (a,e) Smoothed empirical spectral densities. (b,f) Ranked-weight surfaces for ranks 2--50. (c,g) Views along the rank axis, with the leading-weight curve $w_1(T)$ added in black. (d,h) Enlargements of the boxed regions in the side views. The three-dimensional surfaces are used for visualization only; all response and increment statistics are computed from the original discrete weights.}\label{fig:landscapes}
\end{figure*}

Figure~\ref{fig:landscapes} displays the spectral distributions and rank-resolved evolution of the weights in both models. The density surfaces use a smoothed representation $\widetilde\rho_T(w)$ of the empirical distribution, as described in Appendix~\ref{app:density}. A higher density indicates that more weights are concentrated at similar numerical values. The ranked-weight surfaces and their side views relate weight values to ranks, showing both the decrease in the leading weight and the growth and subsequent decline of the largest subleading weights. The main changes in the eight-state Potts model occur over a narrower temperature range than in the Ising model.

To quantify changes along the temperature axis, write $\Delta w_k=w_k(T_{i+1})-w_k(T_i)$ and $h_i=T_{i+1}-T_i$. For one-dimensional empirical distributions containing the same number of equally weighted points, pairing values in sorted order gives the optimal transport~\cite{Vallander1974,PanaretosZemel2019,PeyreCuturi2019}. Hence,
\begin{equation}\label{eq:wasserstein}
 W_1\!\left(\rho_{T_i},\rho_{T_{i+1}}\right)
 =\frac1R\sum_{k=1}^{R}|\Delta w_k|.
\end{equation}
Dividing by the temperature step defines the discrete spectral response
\begin{equation}\label{eq:vw}
 v_W(T_i)=\frac{W_1\!\left(\rho_{T_i},\rho_{T_{i+1}}\right)}{h_i}.
\end{equation}
To report the sum of absolute rank-resolved increments per unit temperature, we use the spectrum-length-rescaled response
\begin{equation}\label{eq:speed}
 Rv_W(T_i)=\frac1{h_i}\sum_{k=1}^{R}|\Delta w_k|.
\end{equation}
Here, $Rv_W$ is the product of the spectrum length $R$ and $v_W$, removing the explicit factor $1/R$ introduced by the equal-mass empirical distribution. For a temperature sequence with fixed $R$, the two responses have the same peak location. The effect of sample count on spectral estimation is examined by the sample-subdivision test in Appendix~\ref{app:split}.

In particular, if only the leading weight decreases over a temperature interval and all other weights are nondecreasing, normalization gives
\begin{equation}\label{eq:single_balance}
 \sum_{k=2}^{R}\Delta w_k=-\Delta w_1.
\end{equation}
Accounting separately for the positive and negative increments in Eq.~\eqref{eq:speed} then yields
\begin{equation}\label{eq:single}
 Rv_W(T_i)=2\frac{-\Delta w_1}{h_i}.
\end{equation}
Under this condition, the full-spectrum response is twice the rate at which the leading weight decreases. Section~\ref{sec:crossing} tests this condition rank by rank and identifies intervals of concurrent subleading growth near the Ising response peak. When subleading weights also decrease, the general expression in Eq.~\eqref{eq:speed} remains applicable.

We select the interval of maximum discrete response by defining
\begin{equation}\label{eq:peak_index}
 i^*=\underset{i}{\operatorname{arg\,max}}\ v_W(T_i),
\end{equation}
and denote its left endpoint by
\begin{equation}\label{eq:tw}
 T_W=T_{i^*}.
\end{equation}
Thus, $T_W$ labels the interval $[T_{i^*},T_{i^*+1}]$. The maximum-response interval is determined independently from the discrete spectra of each simulation. When the condition in Eq.~\eqref{eq:single} holds at the peak, the maximum response identifies the discrete interval over which the leading weight decreases most rapidly.

\begin{figure}[!t]\centering
\includegraphics[width=\linewidth]{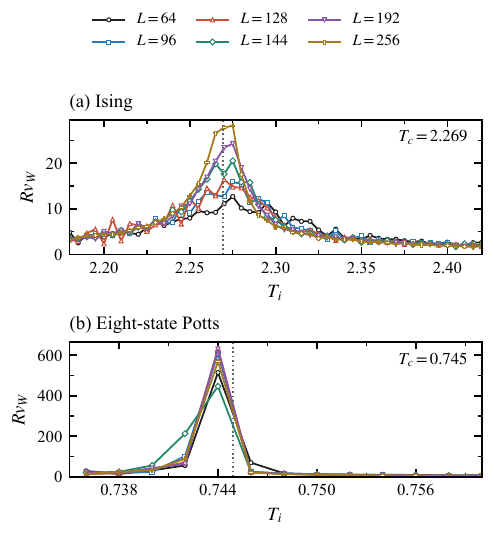}
\caption{Spectrum-length-rescaled response $Rv_W$ for square-lattice Ising and eight-state Potts models at different sizes. Vertical lines indicate $T_c$. The marker $T_W$ denotes the lower endpoint of the interval with the largest response.}\label{fig:resp}
\end{figure}

Figure~\ref{fig:resp} shows that the response peaks of both lattice models lie in their respective critical regions, with a narrower main peak for the eight-state Potts model. The maximum-response interval in the representative eight-state Potts simulation ($L=256$) is $[0.744,0.746]$, which contains the thermodynamic critical temperature $T_c\simeq0.744904$.

This result is consistent with the studies of Hu et al. and Liu et al. that characterize phase transitions through the critical behavior of the leading weight~\cite{Hu2019,Liu2022}. Equation~\eqref{eq:single} additionally establishes a conditional relation between its rate of change and the full-spectrum response.

On the zero-field ferromagnetic square lattice at equilibrium, the leading covariance mode is spatially uniform and its normalized weight is $w_1(T)=\langle m^2\rangle_T$, where $m=N^{-1}\sum_j s_j$ is the magnetization per spin. On an interval where only the leading weight decreases, Eq.~\eqref{eq:single} therefore gives
\begin{equation}\label{eq:response_m2}
 \begin{aligned}
 Rv_W(T_i)&=-2\,\frac{\langle m^2\rangle_{T_{i+1}}-\langle m^2\rangle_{T_i}}
                          {T_{i+1}-T_i}\\
          &\simeq -2\left.\frac{d\langle m^2\rangle}{dT}\right|_{T_i}.
 \end{aligned}
\end{equation}
The first equality is exact for the interval; the derivative is its small-step limit. The Supplemental Material~\cite{SupplementalMaterial} relates this derivative to the specific heat and compares the two peak locations on the square lattice.

\subsection{Overall response and increment composition}
A response peak identifies a temperature range of strong spectral change, but similar responses on opposite sides of the peak need not correspond to the same type of change. Equation~\eqref{eq:speed} sums the absolute increments over all ranks, preserving their overall magnitude but not the ranks at which gains and losses occur. This distinction can be tested by selecting two intervals with comparable responses, one on each side of the peak in the same simulation, and directly comparing their rank-resolved increments.

\begin{figure}[!t]\centering
\includegraphics[width=\linewidth]{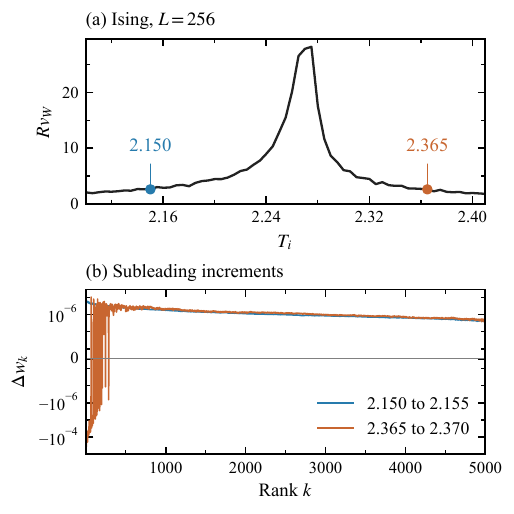}
\caption{(a) Rescaled Wasserstein response $Rv_W$ of the square-lattice Ising model, with the intervals $2.150\to2.155$ and $2.365\to2.370$ marked. (b) Rank-resolved subleading increments in the two intervals.}\label{fig:composition}
\end{figure}

Figure~\ref{fig:composition} presents such a comparison for the square-lattice Ising model with $L=256$. The intervals $2.150\to2.155$ and $2.365\to2.370$ have $Rv_W=2.5831$ and $2.5792$, respectively, differing by approximately $0.15\%$. In the lower-temperature interval, the leading weight decreases and all subleading weights are nondecreasing within numerical tolerance. In the higher-temperature interval, positive and negative subleading increments coexist. Both intervals have a total positive increment of approximately $0.00645$, but subleading ranks account for approximately $95.9\%$ of the total loss in the higher-temperature interval, whereas all loss comes from the leading weight in the lower-temperature interval.

This comparison shows that similar Wasserstein responses can correspond to different rank-resolved increment compositions. After using the response to locate temperature regions of strong change, we therefore examine the allocation of positive increments across ranks and the appearance and evolution of losses at different ranks.

\subsection{Spectral-weight allocation in strong-response regions}\label{sec:gain}
Because the overall response does not uniquely determine increment composition, we now examine how positive increments are allocated across ranks. Gains may be concentrated among the largest weights or distributed throughout the spectral tail; cumulative shares distinguish these allocation patterns.

For the weight change $\Delta w_k=w_k(T_{i+1})\allowbreak-w_k(T_i)$ between adjacent temperatures, define the positive increment at rank $k$ as
\begin{equation}\label{eq:positive_increment}
 g_k(T_i)=\max\{\Delta w_k,0\}.
\end{equation}
Summing over all ranks gives the total positive increment for this temperature step,
\begin{equation}\label{eq:total_gain}
 D_i=\sum_{k=1}^{R}g_k(T_i).
\end{equation}
For $D_i>0$, the share of positive increments assigned to an arbitrary rank set $\mathcal B$ is
\begin{equation}\label{eq:set_gain}
 G_+(\mathcal B;T_i)=\frac{\sum_{k\in\mathcal B}g_k(T_i)}{D_i}.
\end{equation}
Taking $\mathcal B=\{1,\ldots,K\}$ gives the cumulative positive-increment function
\begin{equation}\label{eq:cumulative_gain}
 G_+(K;T_i)=\frac{\sum_{k=1}^{K}g_k(T_i)}{D_i}.
\end{equation}
This function satisfies $G_+(R;T_i)=1$ and is nondecreasing in $K$. A rapid rise at small ranks indicates that positive increments are concentrated near the front of the spectrum, whereas substantial growth at large ranks indicates an appreciable contribution from the tail. The share assigned to any rank interval is the difference between the cumulative values at its endpoints, without requiring a predetermined partition. When $D_i=0$, the two normalized spectra are identical and no increment share is defined.

The cumulative positive-increment function does not itself record where negative increments occur. Let the set of ranks with decreasing weights be
\begin{equation}\label{eq:loss_set}
 \mathcal A_i=\{k:\Delta w_k<0\}.
\end{equation}
Because both adjacent-temperature spectra are normalized, the total positive increment equals the total loss over this set:
\begin{equation}\label{eq:balance}
 D_i=-\sum_{j\in\mathcal A_i}\Delta w_j.
\end{equation}
The cumulative function describes how gains balance the total loss, whether the weights decrease at one rank, over a contiguous interval, or across several disjoint sets of ranks.

We first calculate cumulative curves within the maximum-response interval of each simulation to compare the composition of strong spectral changes across systems.

If only the leading weight decreases in this interval and all other weights are nondecreasing, then $\mathcal A_i=\{1\}$ and the cumulative function reduces to
\begin{equation}\label{eq:leading_only_gain}
 G_+(K;T_W)=\frac{\sum_{k=2}^{K}\Delta w_k}{-\Delta w_1},
 \qquad K\ge2.
\end{equation}
Equation~\eqref{eq:leading_only_gain} is the single-loss case of Eq.~\eqref{eq:cumulative_gain}: the cumulative subleading gain is normalized by the loss of the leading weight.

When only the leading weight decreases, its loss fixes the total subleading gain but not how that gain is distributed. Comparing the relative composition of such normalized shares is related to the central problem of compositional data analysis~\cite{Aitchison1982}. To distinguish proportion-preserving growth from selective growth, define the conditional weights of the initial subleading spectrum, for $1-w_1(T_i)>0$, as
\begin{equation}\label{eq:conditional_weight}
 r_k(T_i)=\frac{w_k(T_i)}{1-w_1(T_i)},\qquad k\ge2.
\end{equation}
The corresponding proportion-preserving reference is
\begin{equation}\label{eq:baseline}
 H(K;T_i)=\sum_{k=2}^{K}r_k(T_i).
\end{equation}
Under concurrent subleading growth, $G_+=H$ if the subleading weights increase in their original proportions. If $G_+>H$, the subleading components among the first $K$ ranks receive a larger share of the gain than their initial share; if $G_+<H$, they receive a smaller share. For example, initial conditional weights $(0.5,0.3,0.2)$ require shares of $50\%$, $30\%$, and $20\%$ of the total gain for proportion-preserving growth. Equal absolute gains instead assign one third to each rank. The latter produce $y=x$ on the normalized rank axis and generally differ from $H$.

\begin{figure}[!t]\centering
\includegraphics[width=\linewidth]{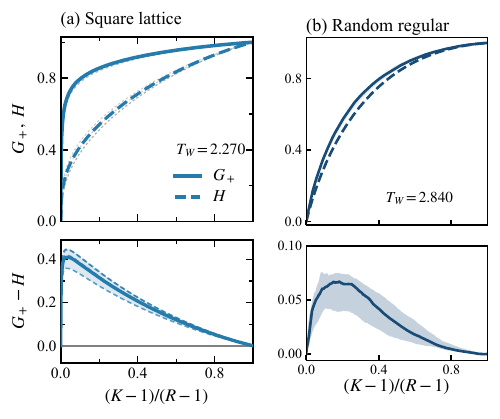}
\caption{Increment composition at the response maxima. (a) Square-lattice Ising, $L=256$, $2.270\to2.275$. (b) Random-regular Ising, $N=10\,000$, $2.840\to2.845$. Lower panels: $G_+-H$. The highlighted curves show one representative simulation for each system. In the upper panels, solid and dashed curves denote $G_+$ and $H$, respectively. Shading spans the pointwise minimum and maximum across all five independent simulations. Thin curves in (a) show the other simulations.}\label{fig:net}
\end{figure}

We begin by comparing different connectivity structures within their respective maximum-response intervals. Figure~\ref{fig:net}(a) shows $G_+$, $H$, and their difference for the square-lattice Ising model. For $L=256$, no subleading loss above numerical tolerance is detected in the peak interval of any of the five independent simulations, so Eq.~\eqref{eq:leading_only_gain} applies. The curve $G_+$ lies substantially above $H$, with maximum cumulative deviations of $0.359$--$0.448$, showing that the largest subleading weights together account for a greater share of the gain than their initial share of the subleading spectrum.

The square-lattice result raises the question of whether the gains remain concentrated among the largest subleading weights when the Ising interaction is retained but the connectivity is changed. The random regular graphs studied here have degree four, the same coordination number as the square lattice, but lack lattice translational symmetry. Figure~\ref{fig:net}(b) compares the gains with the proportional reference on five such graphs ($N=10\,000$). Their response maxima occur at $T_W=2.810$--$2.840$. At these maxima, $\max_K|G_+-H|$ is $0.0422$--$0.0757$, compared with $0.359$--$0.448$ on the square lattice. Ranks 101--5000 account for $88.62\%$--$91.17\%$ of the total gain on the graphs. Thus, for the same Ising interaction, gains favor the largest subleading weights on the square lattice but follow the initial subleading proportions more closely on the random regular graphs. Spectral markers and thermodynamic peaks for the same graphs are reported in the Supplemental Material~\cite{SupplementalMaterial}.

\begin{figure*}[!t]\centering
\includegraphics[width=.88\textwidth]{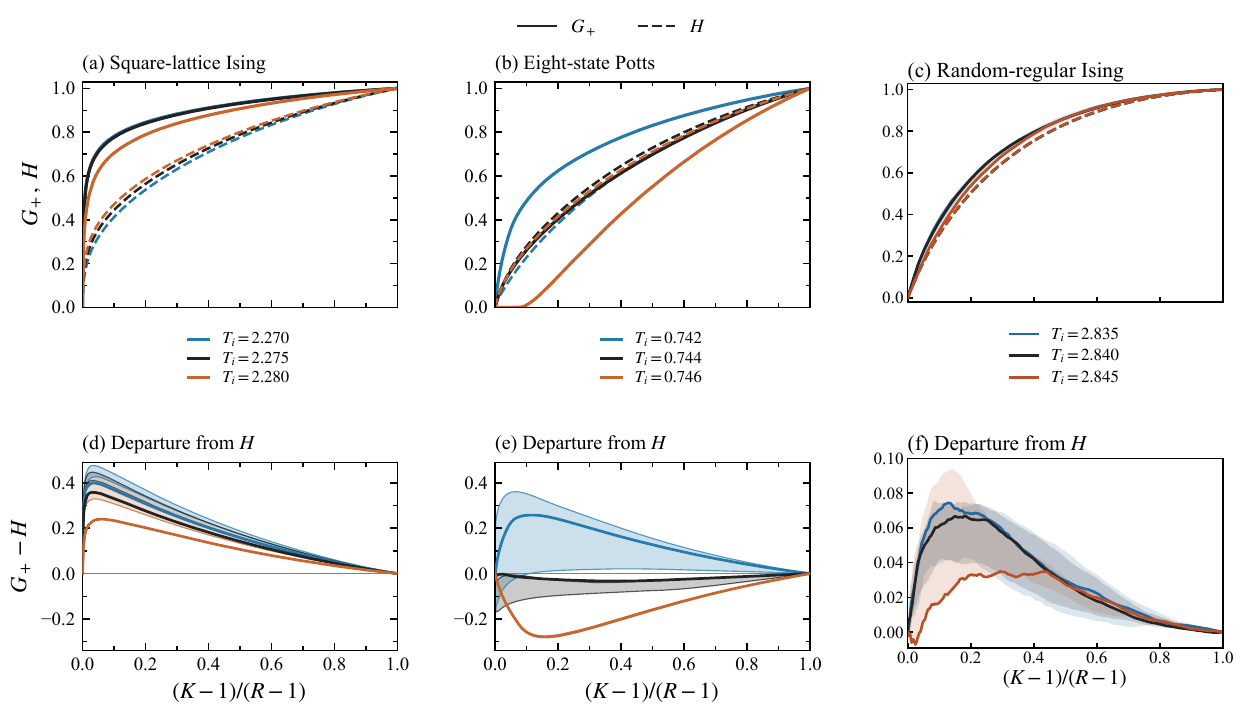}
\caption{Increment composition before (blue), at (black), and after (orange) the response maximum in each simulation. (a)--(c) Cumulative gains and their proportional references for square-lattice Ising, eight-state Potts (both $L=256$), and random-regular Ising ($N=10\,000$). (d)--(f) The corresponding differences $G_+-H$. Panel (f) uses a different vertical scale. The highlighted curves show one representative simulation for each system. In the upper panels, solid and dashed curves denote $G_+$ and $H$, respectively. Shading spans the pointwise minimum and maximum across all five independent simulations. Each simulation is aligned at its own response maximum. The curves in (c,f) refer to the same graph as in Fig.~\ref{fig:net}(b). The temperatures in the legends are the lower endpoints of the intervals. The temperature steps are $0.005$ for Ising and $0.002$ for Potts.}\label{fig:gain}
\end{figure*}

The comparison above uses the maximum-response interval as a starting point. Because $T_W$ is the left-endpoint marker of a discrete temperature interval and its location is affected by the finite temperature step and sampling fluctuations, we examine the sensitivity of increment composition to interval selection. For each simulation, we compare the interval immediately before its response maximum, the maximum-response interval itself, and the interval immediately after it. For each interval in Fig.~\ref{fig:gain}, we compute $G_+$ from the change between the two endpoint spectra and $H$ from the spectrum at the lower temperature.

In all three intervals, the largest subleading weights on the square Ising lattice account for a greater cumulative share of the gain than predicted by $H$. On the random regular graphs, the allocation remains close to $H$ on either side of the peak: across the five graphs and all three intervals, $\max_K|G_+-H|$ ranges from $0.0350$ to $0.0938$. The eight-state Potts model exhibits a different temperature dependence. In the representative interval $0.742\to0.744$, $G_+$ exceeds $H$, with a maximum absolute cumulative deviation of approximately $0.258$. In the maximum-response interval $0.744\to0.746$, the curves are close, with a maximum deviation of approximately $0.033$. In $0.746\to0.748$, the difference becomes predominantly negative, with a maximum absolute deviation of approximately $0.280$. Thus, the rank preference of positive increments relative to the initial composition changes substantially over adjacent intervals, rather than merely changing in overall magnitude.

\begin{figure}[!ht]
\centering\includegraphics[width=\linewidth]{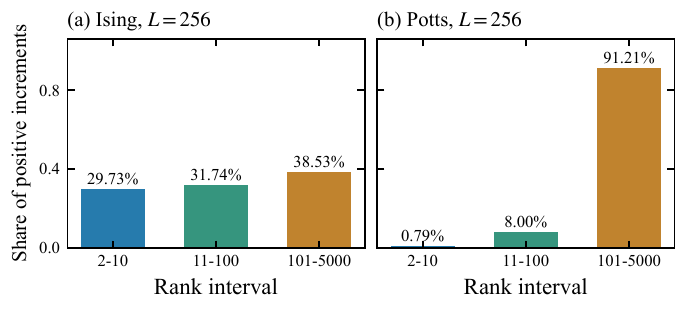}
\caption{Fixed-rank-bin representation of cumulative positive increments on square lattices ($L=256$). (a) Ising, $2.275\to2.280$. (b) Eight-state Potts, $0.744\to0.746$. The bins contain ranks 2--10, 11--100, and 101--5000. Bar heights are differences of $G_+$ at the corresponding bin boundaries, with the total positive increment $D_i$ as the common denominator.}\label{fig:bands}
\end{figure}

The changes in the sign of the Potts deviations before, at, and after the response maximum show that a single cumulative curve at the peak cannot summarize its neighborhood. This rapid variation is consistent with concentrated reorganization near the model's first-order transition. Together with the comparison between the two Ising networks, cumulative increment analysis distinguishes ensembles with different connectivity structures and reveals allocation changes associated with different models.
Figure~\ref{fig:bands} presents these differences using fixed rank intervals. In the representative $L=256$ square-lattice Ising simulation, ranks 2--10, 11--100, and 101--5000 receive $29.73\%$, $31.74\%$, and $38.53\%$ of the total positive increment, respectively. The corresponding Potts shares are $0.79\%$, $8.00\%$, and $91.21\%$. Cumulative curves and rank-bin statistics thus reveal different compositions of strong spectral responses: the first hundred Ising weights receive most of the positive increment, whereas Potts gains occur predominantly beyond rank 100. The different cumulative curves for the same Ising interaction on two networks further show that increment allocation depends not only on the spin model but also on the statistical properties of configuration ensembles on different connectivity structures.

\subsection{Coexisting spectral gains and losses and the intervening region}\label{sec:crossing}
Cumulative positive increments compare gains across ranks but do not identify which ranks lose weight. Along the temperature axis, if only the leading weight decreases while the others grow concurrently, the subleading spectrum can change its relative composition even though its components change in the same direction. Once some subleading increments become negative, the spectrum evolves from concurrent growth to coexisting gains and losses. Beyond changes in response magnitude and increment composition, an intervening temperature region may therefore connect these two patterns near the response maximum. Characterizing this evolution requires the distribution and persistence of losses as well as gains.

\begin{figure*}[!t]\centering
\includegraphics[width=\textwidth]{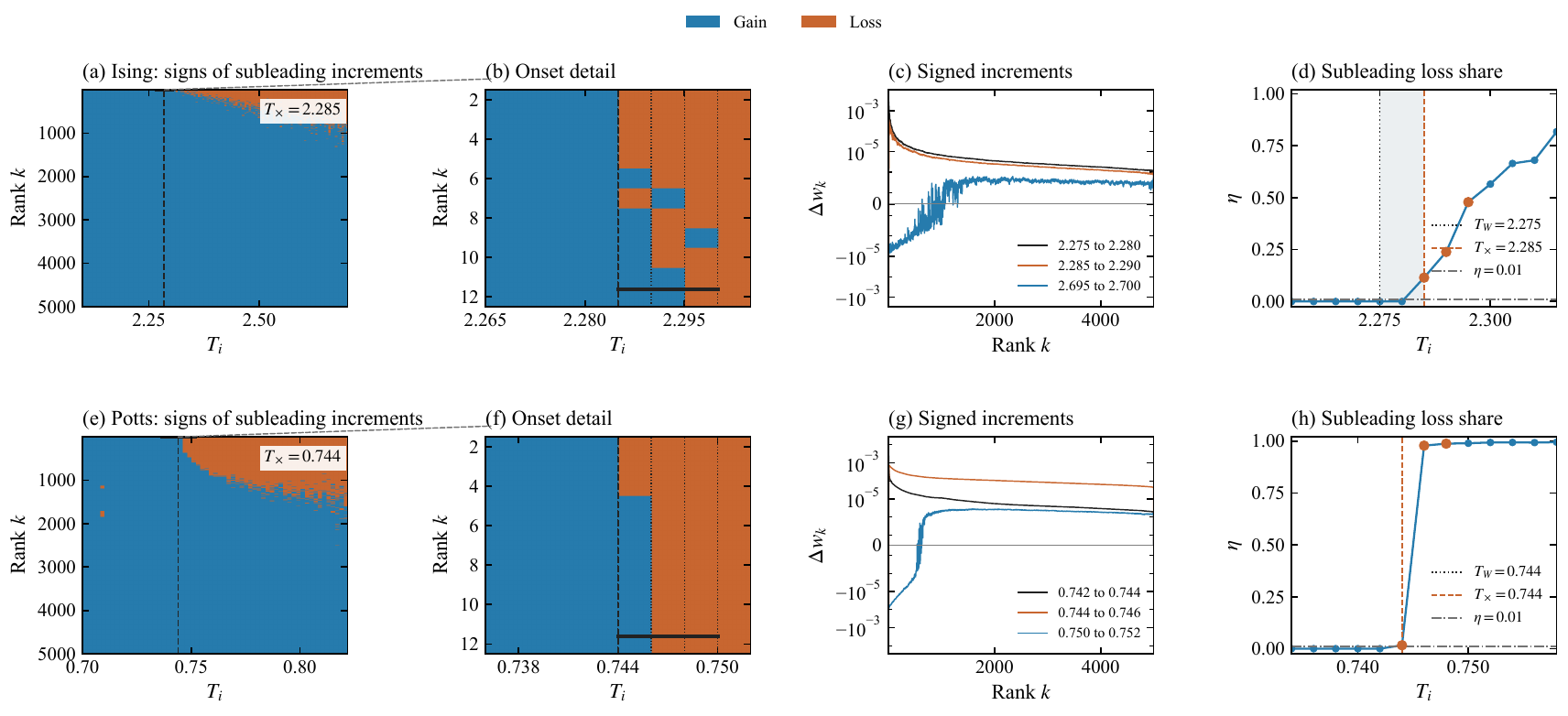}
\caption{Upper row: Ising; lower row: eight-state Potts ($L=256$). (a,e) Temperature--rank maps of subleading increments; blue and orange denote gains and losses. (b,f) Enlarged views of the largest subleading weights. Black horizontal bars mark the three consecutive qualifying intervals used to determine $T_\times$. (c,g) Rank-resolved increments in selected temperature intervals. (d,h) Subleading loss fraction $\eta$. Vertical lines indicate $T_W$ and $T_\times$; gray shading in (d) marks their separation. The markers coincide in (h).}\label{fig:crossing}
\end{figure*}

For adjacent temperatures, define the loss at rank $k$ by
\begin{equation}\label{eq:loss}
 \ell_k(T_i)=\max\{-\Delta w_k,0\}.
\end{equation}
Summing over all ranks gives the total loss
\begin{equation}\label{eq:total_loss}
 L_i=\sum_{k=1}^{R}\ell_k(T_i).
\end{equation}
Since the spectral weights sum to one at both temperatures, the total loss equals the total positive increment, $L_i=D_i$. For an arbitrary rank set $\mathcal B$, define its loss contribution as
\begin{equation}\label{eq:set_loss}
 E_{\mathcal B}(T_i)=\sum_{k\in\mathcal B}\ell_k(T_i).
\end{equation}
For $L_i>0$, its fraction of the total loss is
\begin{equation}\label{eq:set_loss_share}
 \eta_{\mathcal B}(T_i)=\frac{E_{\mathcal B}(T_i)}{L_i}.
\end{equation}
This definition applies to an individual rank, a contiguous rank interval, or an arbitrary rank set. It measures how much loss is carried by the selected ranks, not how many of them lose weight.

Within the concurrent-growth region of square-lattice Ising, the leading weight accounts for all loss. To determine whether other ranks begin to lose weight as temperature increases, we take $\mathcal B=\{2,\ldots,R\}$ and define the subleading loss
\begin{equation}\label{eq:subleading_loss}
 E_i=\sum_{k=2}^{R}\ell_k(T_i),
\end{equation}
and its fraction of the total loss,
\begin{equation}\label{eq:eta}
 \eta(T_i)=\frac{E_i}{D_i}.
\end{equation}
The subleading loss fraction is thus a particular choice of the general rank-set loss fraction. If only the leading weight decreases, $\eta=0$; if subleading ranks carry any loss, $\eta>0$. For an unchanged spectrum, we set $\eta=0$ by convention.

The signs of rank-resolved increments locate gains and losses, whereas $\eta$ measures the relative share of subleading loss. Temperature--rank maps use blue for gains and orange for losses, revealing where losses first occur and how they spread with increasing temperature. To identify persistent coexistence of gains and losses, we determine its onset by combining the subleading loss fraction with a persistence criterion.

We use a numerical tolerance of $10^{-12}$ for increment signs. An interval qualifies as a coexistence interval when the subleading spectrum contains both positive and negative increments exceeding this tolerance in magnitude and $\eta\ge0.01$. If three consecutive intervals satisfy both conditions, the left endpoint of the first defines the onset of persistent coexistence, $T_\times$. The tolerance distinguishes resolved changes from roundoff-scale variations, the loss-fraction threshold excludes relatively negligible losses, and the persistence requirement excludes isolated threshold crossings.

Figures~\ref{fig:crossing}(a)--(d) show the square-lattice Ising results for $L=256$. The displayed maximum-response interval is $2.275\to2.280$, where the subleading weights grow concurrently. The subleading loss fraction remains close to zero in the next interval, and the sequence of qualifying intervals begins at $T_\times=2.285$. In each of the five independent repetitions, the three intervals with left endpoints $2.270$, $2.275$, and $2.280$ exhibit a decreasing leading weight and nondecreasing remaining weights within numerical tolerance. This provides an empirical example of the conditional relation in Sec.~\ref{sec:response}. Losses first appear among the largest subleading weights and extend to more ranks as temperature increases.

The corresponding Potts results are shown in Figs.~\ref{fig:crossing}(e)--(h). In the displayed peak interval $0.744\to0.746$, the subleading loss fraction is approximately $0.0164$, above the threshold. Its values in the next two intervals are approximately $0.978$ and $0.987$, satisfying the persistence criterion and giving $T_\times=T_W=0.744$. Compared with the gradual increase in the Ising loss fraction, persistent coexistence and the change in loss composition occur over a narrower temperature range in Potts.

To compare the ordering of the response maximum and the onset of persistent coexistence, define the signed temperature separation
\begin{equation}\label{eq:separation}
 \Delta T_{\mathrm{sep}}=T_\times-T_W.
\end{equation}
A positive value places persistent coexistence after the response maximum, a negative value places it before the maximum, and zero places both markers in the same sampled interval. Table~\ref{tab:temps} lists the individual results for $L=256$. For square-lattice Ising, $T_W$ ranges from $2.265$ to $2.275$, whereas $T_\times=2.285$ in all repetitions, giving separations of $0.010$--$0.020$. The Potts separations range from $-0.002$ to $0.002$, at most one step on the present temperature grid.

\begin{table}[!ht]\centering
\caption{Maximum-response locations and onsets of persistent coexistence in five independent square-lattice simulations with $L=256$. Both are labeled by interval left endpoints.}\label{tab:temps}
\begin{ruledtabular}
\begin{tabular}{ccccc}
 & \multicolumn{2}{c}{Ising} & \multicolumn{2}{c}{Eight-state Potts}\\
Run & $T_W$ & $T_\times$ & $T_W$ & $T_\times$\\\hline
0 & 2.275 & 2.285 & 0.744 & 0.742\\
1 & 2.270 & 2.285 & 0.744 & 0.744\\
2 & 2.270 & 2.285 & 0.744 & 0.742\\
3 & 2.265 & 2.285 & 0.744 & 0.744\\
4 & 2.265 & 2.285 & 0.744 & 0.746\\
\end{tabular}
\end{ruledtabular}
\end{table}

In square-lattice Ising, losses spread gradually from the largest subleading weights to lower-weight modes. In eight-state Potts, the composition of the loss changes abruptly: in Fig.~\ref{fig:crossing}(h), the subleading share of the total loss rises from $1.64\%$ in the peak interval to $97.8\%$ in the next. We now examine how the separation between the two spectral markers varies with lattice size.

\subsection{Finite-size dependence of the spectral markers}\label{sec:size}
We examine how the separation between the two spectral markers changes with the lattice size. In each of five independent simulations at fixed $L$, $T_W$ is the left endpoint of the interval with the largest $Rv_W$, and $T_\times$ is the left endpoint of the first interval in the earliest sequence of three consecutive intervals satisfying the gain--loss criterion of Sec.~\ref{sec:crossing}. Both markers are obtained on the original temperature grid. We compute $\Delta T_{\rm sep}=T_\times-T_W$ within each simulation before summarizing the five values at each size. We summarize the two marker temperatures separately.

For the periodic square-lattice Ising model, the leading shift of the specific-heat peak is proportional to $1/L$~\cite{FerdinandFisher1969}. Peak temperatures of both the specific heat and susceptibility have been extrapolated as functions of $1/L$~\cite{Caparica2012}. We use the same variable to compare the spectral markers at $L=96,128,144,192,256$, all with $R=5000$. For each observable $Y\in\{T_W,T_\times,\Delta T_{\rm sep}\}$, we fit the size dependence of the mean and median separately. With $y_L$ denoting the chosen summary of the five simulations at size $L$, the fitted function is
\begin{equation}\label{eq:size_fit}
 \widehat Y(L)=a+b/L .
\end{equation}
All sizes carry equal weight. The coefficients minimize
\begin{equation}\label{eq:size_objective}
 \sum_L (y_L-a-b/L)^2 .
\end{equation}
Each fit has its own slope and intercept. For the medians we obtain
\begin{equation}\label{eq:size_lines}
 \begin{aligned}
 \widehat T_W(L)&=2.266122+0.711325/L,\\
 \widehat T_\times(L)&=2.269706+3.834217/L,\\
 \widehat{\Delta T}_{\rm sep}(L)&=0.003584+3.122892/L .
 \end{aligned}
\end{equation}
For the means, the intercepts are $2.266417$, $2.270429$, and $0.004012$, in the same order. The corresponding slopes are $0.697446$, $3.612145$, and $2.914699$. For eight-state Potts, we report the median separation at each lattice size.

\begin{figure}[!htbp]
\centering
\includegraphics[width=\columnwidth]{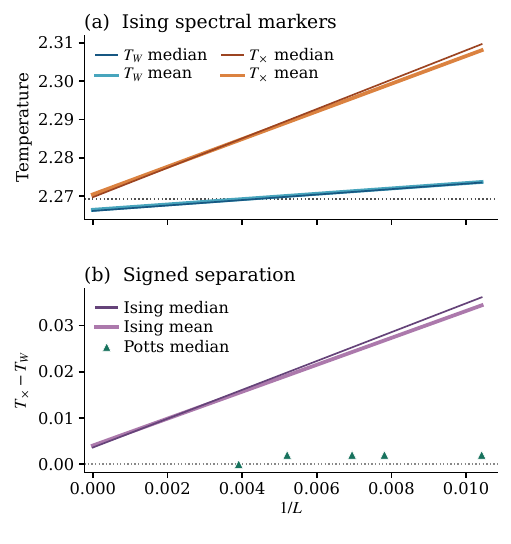}
\caption{Finite-size dependence of the lattice spectral markers. (a) Ising $T_W$ and $T_\times$; the dotted line marks the exact $T_c$. (b) Within-simulation separation $T_\times-T_W$. For Ising, the dark and light solid lines of each color family are separate fits to the medians and means, respectively. The fits extend to $1/L=0$ without a common-intercept constraint. Triangles in (b) denote the eight-state Potts medians.}\label{fig:size}
\end{figure}

Figure~\ref{fig:size}(a) shows a larger shift in $T_\times$ than in $T_W$. Between $L=96$ and $256$, their medians decrease from $2.310$ to $2.285$ and from $2.275$ to $2.270$, respectively. The two median-fit intercepts differ from the exact $T_c$ by $-0.00306$ and $+0.00052$ for $T_W$ and $T_\times$, respectively; the mean fits give shifts of the same signs.

In Fig.~\ref{fig:size}(b) the median Ising separation decreases from $0.035$ to $0.015$ across the five sizes. Its extrapolated intercept is $0.00358$ for the median and $0.00401$ for the mean, both below the temperature spacing of $0.005$. The two Ising markers thus extrapolate to the same critical neighborhood. The eight-state Potts median is already $0.002$ at $L=96$ and remains at that value through $L=192$, before reaching zero at $L=256$.

\section{Discussion}\label{sec:disc}
The spatial randomization isolates the role of spin arrangement: at fixed magnetization, the projection of each configuration onto the uniform mode is preserved, so the leading weight changes little while the nearest-neighbor correlation and the subleading weights change markedly [Fig.~\ref{fig:ctrl}]. The subleading spectrum thus resolves spatial organization beyond the collective magnetization fluctuation carried by the leading mode~\cite{Wang2016,Hu2017,Hu2019}.

%PCA and eigen microstate studies have related the leading mode to macroscopic order and its spectral weight to condensation near a phase transition~\cite{Wang2016,Hu2017,Hu2019}. The spatial randomization isolates the role of spin arrangement: it preserves each configuration's magnetization and hence its projection onto the uniform mode. The leading weight changes little, while the nearest-neighbor correlation and the subleading weights change markedly [Fig.~\ref{fig:ctrl}]. Spatial randomization preserves the uniform magnetization fluctuation but changes the subleading spectrum.

On the zero-field square Ising lattice, a strong spectral response on an interval where only $w_1$ decreases marks a rapid loss of the magnetization second moment [Eq.~\eqref{eq:response_m2}]. In the small-step limit this response is $2Q c_V$, where $Q=-d\langle m^2\rangle/de$ and $e$ is the mean energy per spin [Supplemental Material~\cite{SupplementalMaterial}, Eq.~\ifdefined\ArticleOnly(S16)\else\eqref{eq:d_product}\fi{}]. A positive $Q$ that varies little across a pronounced specific-heat peak can thus account for the proximity of the two peaks, as observed on the square lattice. The response magnitude alone does not specify which ranks absorb the gain.

At the response maximum, the two network geometries yield different gain distributions for the same Ising interaction [Fig.~\ref{fig:net}]. On the square lattice, the largest subleading weights together gain a greater share than their initial proportions would predict. On the random regular network, gains follow the initial proportions more closely. Network connectivity thus affects the allocation of fluctuation weight as well as collective behavior~\cite{Dorogovtsev2008}. Translational symmetry provides one possible explanation for the lattice result: the equilibrium covariance is diagonal in a Fourier basis, so enhanced long-wavelength correlations could favor a few high-weight modes. Connections between PCA modes and Fourier components in classical spin systems support this interpretation~\cite{Hu2017}. A random regular graph lacks the lattice translation symmetry that organizes these modes by wave vector.

The two lattice models differ in how the preferred ranks change with temperature [Fig.~\ref{fig:gain}]. On both sides of the square-lattice Ising response maximum, the largest subleading weights together receive a greater share of the gain than predicted by the proportion-preserving reference. In eight-state Potts the preference reverses: positive increments favor the front of the spectrum before the peak and the tail after it. The first-order transition provides a physical setting for this reversal~\cite{Baxter1973,Binder1987}. As the relative populations of the ordered and disordered phases change, the covariance changes through both the fluctuations within each phase and the difference between the phase means. Conditioning configurations on energy would distinguish these two contributions and test which accompanies the reversal of rank preference.

Rank selectivity and competition describe different aspects of redistribution. All subleading weights can grow together even when some gain much more than others. Persistent coexistence of gains and losses within the subleading spectrum constitutes competition among subleading eigen microstates for a share of the total fluctuation weight; $T_\times$ marks its onset [Fig.~\ref{fig:crossing}]. In square-lattice Ising this competition develops gradually: the overall response peaks first, then losses appear among the largest subleading weights and spread to more ranks. The median separation $T_\times-T_W$ decreases from $0.035$ at $L=96$ to $0.015$ at $L=256$ [Fig.~\ref{fig:size}]. We interpret the two markers as finite-size signatures of the same Ising transition: one locates the fastest overall redistribution, the other the onset of competition within the subleading spectrum. In eight-state Potts, by contrast, the abrupt reorganization brings the two markers into the same narrow transition region. Relating the competing modes to real-space clusters offers a way to compare these observations with higher-order structural signals near the principal transition~\cite{SitarachuBachmann2022,LiuPotts2025}.

\section{Conclusions}\label{sec:end}
A decrease in the leading weight fixes the net gain of the subleading spectrum but leaves open which ranks receive it. We find that the allocation depends on both connectivity and temperature. At the response maximum of the square-lattice Ising model, the largest subleading weights gain well beyond their initial proportions, with the cumulative departure from the proportion-preserving reference reaching $0.36$--$0.45$ across simulations; on random regular Ising networks this departure is only $0.04$--$0.08$, and the gains track the initial proportions. In eight-state Potts the preferred ranks reverse across the first-order transition, from the front of the subleading spectrum before the response maximum to the spectral tail after it.

Selective growth can occur while all subleading weights are increasing; persistent coexistence of gains and losses marks the onset of competition within the subleading spectrum at $T_\times$. On finite square Ising lattices the response peaks first, and losses then appear among the largest subleading weights and spread to more ranks. The median separation $T_\times-T_W$ narrows from $0.035$ at $L=96$ to $0.015$ at $L=256$, and its extrapolated value of $0.0036$--$0.0040$ falls below the temperature step, consistent with the two markers approaching the same critical neighborhood. In eight-state Potts the reorganization is abrupt: the subleading share of the total loss rises from about $2\%$ to $98\%$ within one temperature step, and both markers fall in the same narrow transition region.

The randomization control underlines this division of labor: randomizing spin positions at fixed magnetization leaves the leading weight nearly unchanged while reorganizing the subleading spectrum, so that information about spatial correlations resides beyond the leading mode. Moreover, on the zero-field square lattice the leading weight equals $\langle m^2\rangle$ exactly, and on intervals where only it decreases the spectral response reduces to $2Qc_V$, tying the spectral response directly to the specific heat. Conditioning the Potts configurations on energy would clarify the origin of the rank-preference reversal and is a natural next step.

%A decrease in the leading weight fixes the net gain of the subleading spectrum but leaves open which ranks receive it. We find that the allocation depends on both connectivity and temperature. On the square Ising lattice the largest subleading weights together gain a greater share than their initial proportions predict; on random regular Ising networks the gains more closely preserve those proportions. In eight-state Potts the preferred ranks change across the transition: the front of the subleading spectrum gains preferentially before the response maximum and the tail gains preferentially after it.

%Selective growth can occur while all subleading weights are increasing. Persistent coexistence of gains and losses marks competition among the subleading eigen microstates. The temperature at which this competition sets in, $T_\times$, and the temperature of fastest spectral change, $T_W$, resolve two aspects of the transition. On finite square Ising lattices the response peaks first and competition develops gradually. Their separation narrows with increasing size, and the two markers point to the same Ising critical temperature in the thermodynamic limit. In eight-state Potts the reorganization is abrupt, with both markers concentrated in the same narrow temperature region.

\begin{acknowledgments}
National Natural Science Foundation Grant Nos. 12575033, 12304257 and 12574237. Wei Liu acknowledges support from the Natural Science Basic Research Program of Shaanxi (Program No. 2026JC-YBMS-0038). The authors also acknowledge the assistance of ChatGPT (OpenAI) and Kimi (Moonshot AI) in language editing and manuscript refinement.
\end{acknowledgments}

\appendix
\section{Simulation parameters and data processing}\label{app:param}
Square-lattice sizes are $L=64,96,128,144,192,256$, with five independent simulations per size and $M=5000$ configurations per temperature. The spectrum length is $R=\min(L^2,M)$, giving 4096 for $L=64$ and 5000 for the other sizes. Ising temperatures span $[2.100,2.700]$ in steps of $0.005$, and eight-state Potts temperatures span $[0.700,0.822]$ in steps of $0.002$. Table~\ref{tab:thermal} lists the equilibration lengths and the spacing between stored configurations. For the Ising sampler, one exchange cycle consists of one Glauber sweep per replica followed by an exchange attempt between neighboring temperatures.
\begin{table}[htbp]\centering
\caption{Square-lattice simulations: equilibration lengths for the Ising and eight-state Potts models and the recorded sampling interval (cycles between successive stored configurations). Both models use the spacing listed in the last column.}\label{tab:thermal}
\begin{ruledtabular}
\begin{tabular}{rrrr}
$L$ & Ising & Eight-state Potts & Interval\\\hline
64 & 20000 & 2000 & 100\\
96 & 20000 & 20000 & 100\\
128 & 20000 & 20000 & 100\\
144 & 20000 & 20000 & 100\\
192 & 40000 & 40000 & 200\\
256 & 70000 & 70000 & 350\\
\end{tabular}
\end{ruledtabular}
\end{table}

Spectral weights in each simulation are normalized according to Eq.~\eqref{eq:weight}, with small negative eigenvalues caused by roundoff set to zero. Spectral responses, increment compositions, and onsets of persistent coexistence are calculated independently from the discrete spectra of each simulation.

Spatial randomization and sample subdivision use independent $L=100$ Ising trajectories with 2000 configurations per temperature over $[2.22,2.33]$ in steps of $0.01$. Five independent configuration-wise randomizations are performed at each temperature; the red curves in Fig.~\ref{fig:ctrl} are their mean weights. Random-regular Ising configurations are sampled using Wolff cluster updates on independent degree-four networks with $N=10\,000$. The temperature step is $0.005$.

Figures~\ref{fig:net} and \ref{fig:gain} show individual simulation curves together with pointwise min--max envelopes across realizations~\cite{SunGenton2011,Martens2010}.

Figure~\ref{fig:gain} aligns the comparison to each simulation's
own maximum-response interval, using the preceding interval,
the maximum-response interval, and the following interval.
The reference $H$ for each interval is calculated from its
left-endpoint spectrum. The temperature steps are $0.005$
for both Ising networks and $0.002$ for eight-state Potts.

\section{Construction of spectral-density surfaces}\label{app:density}
We visualize the empirical spectrum using kernel density estimation~\cite{Rosenblatt1956,Parzen1962}, with the Gaussian kernel
\begin{equation}\label{eq:kernel}
 \mathcal K(u)=\frac{1}{\sqrt{2\pi}}\exp\!\left(-\frac{u^2}{2}\right).
\end{equation}
Reflection at the origin accounts for the nonnegative support~\cite{Schuster1985}. For $w\ge0$, the resulting density is
\begin{equation}\label{eq:density}
 \widetilde\rho_T(w)=\frac{1}{Rb}\sum_{k=1}^{R}\sum_{s=\pm1}
 \mathcal K\!\left(\frac{w-s\,w_k(T)}{b}\right).
\end{equation}
The two terms for each $k$ are centered at $w_k(T)$ and its reflection $-w_k(T)$. The bandwidth $b$ is held fixed across all displayed temperatures of a given model. We use $b=1.3720\times10^{-5}$ for Ising in Fig.~\ref{fig:landscapes}(a) and $b=1.3245\times10^{-5}$ for eight-state Potts in Fig.~\ref{fig:landscapes}(e). Each spectral weight carries probability $1/R$ in the empirical distribution. The density is normalized over the full spectrum, and the plots show the densely populated small-weight region.

Shape-preserving piecewise cubic interpolation~\cite{FritschButland1984} connects adjacent density sections along the temperature axis. The ranked-weight surfaces use the same display interpolation, whereas two-dimensional weight curves connect the discrete points directly. The quantities $W_1$, $Rv_W$, $G_+$, $H$, $\eta$, $T_W$, and $T_\times$ are all calculated from the original discrete spectra.

\makeatletter\@booleantrue\raggedcolumn@sw\makeatother
\section{Sample-subdivision test}\label{app:split}
\begin{figure}[!htbp]
\centering
\includegraphics[width=.97\linewidth,height=.52\textheight,keepaspectratio]{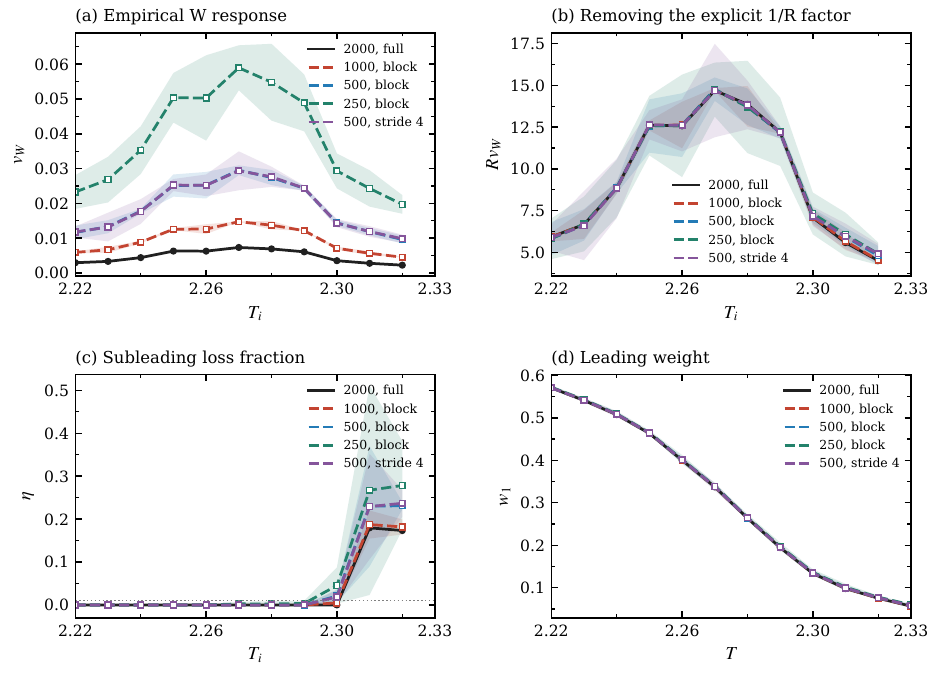}
\caption{Sample-subdivision test using independent $L=100$ Ising trajectories. The quantities $v_W$, $Rv_W$, the subleading loss fraction, and the leading weight are compared for different sample counts. Shading denotes the standard deviation across subsets of the same trajectory.}\label{fig:sample}
\end{figure}

Independent Ising trajectories are divided into contiguous blocks or subsampled at regular intervals; each subset is recentered before its singular values are computed. For the complete 2000-configuration sample, $Rv_W=14.690$ over $2.27\to2.28$. Contiguous blocks of 1000, 500, and 250 configurations yield mean values of $14.749$, $14.770$, and $14.742$, with between-block standard deviations of $0.087$, $0.699$, and $1.618$, respectively (Fig.~\ref{fig:sample}).

Figures~\ref{fig:sample}(a,b) show the unrescaled response $v_W$ and the rescaled response $Rv_W$; Figs.~\ref{fig:sample}(c,d) show the subleading loss fraction and leading weight for different sample subdivisions. 
Spectrum-length rescaling removes the \mbox{explicit} $1/R$ factor; among the subdivisions compared, the between-block standard deviation of $Rv_W$ increases as the number of configurations per subset decreases.

\nocite{Griffiths1967I}
\ifdefined\CombinedEdition
\else
  \bibliography{references.bib}
\fi

\ifdefined\CombinedEdition\expandafter \fi

\clearpage
\onecolumngrid
\ifdefined\CombinedEdition\else
\documentclass[aps,pre,onecolumn,amsmath,amssymb,longbibliography]{revtex4-2}
\ifdefined\pdfminorversion\pdfminorversion=7\relax\fi
\usepackage{graphicx,bm,xcolor}
\usepackage{tikz}
\usetikzlibrary{arrows.meta,positioning}
\graphicspath{{figures/}}
\definecolor{linkblue}{RGB}{20,70,145}
\usepackage[colorlinks=true,linkcolor=linkblue,citecolor=linkblue,urlcolor=linkblue]{hyperref}
\begin{document}
\fi

\raggedbottom
\setcounter{figure}{0}
\setcounter{equation}{0}
\setcounter{table}{0}
\renewcommand{\thefigure}{S\arabic{figure}}
\renewcommand{\theequation}{S\arabic{equation}}
\renewcommand{\thetable}{S\arabic{table}}
\renewcommand{\theHfigure}{supp.\arabic{figure}}
\renewcommand{\theHequation}{supp.\arabic{equation}}
\renewcommand{\theHtable}{supp.\arabic{table}}
\begin{center}
{\Large\bfseries Supplemental Material for\\[3pt]
Reorganization of eigen microstate spectral weights near phase transitions\par}
\medskip
Jiashun Ji,\textsuperscript{1}
Wei Liu,\textsuperscript{1,\ensuremath{\ast}}
Fangfang Wang,\textsuperscript{2}
Kai Qi,\textsuperscript{3} and Zengru Di\textsuperscript{2}\par
\smallskip
{\small\itshape
\textsuperscript{1}College of Sciences, Xi'an University of Science and Technology, Xi'an 710054, China\par
\textsuperscript{2}School of Systems Science, Beijing Normal University, Beijing 100875, China\par
\textsuperscript{3}2020 X-Lab, Shanghai Institute of Microsystems and Information Technology,\\
Chinese Academy of Sciences, Shanghai 200050, China\par}
\end{center}
\begingroup
\makeatletter
\ifdefined\ltx@footnote@pop\ltx@footnote@pop\fi
\makeatother
\renewcommand{\thefootnote}{\fnsymbol{footnote}}
\footnotetext[1]{Contact author: \href{mailto:weiliu@xust.edu.cn}{weiliu@xust.edu.cn}}
\endgroup
\section*{I. The uniform Ising mode and the specific heat}

\subsection*{The weight carried by magnetization fluctuations}
Consider a finite ferromagnetic Ising lattice with periodic boundary conditions in zero field. The spin configuration is $\bm s=(s_1,\ldots,s_N)^{\mathsf T}$, with $s_j=\pm1$ at site $j$ and $N$ sites in total. Angular brackets $\langle\cdot\rangle_T$ denote an equilibrium average at temperature $T$; an overbar denotes an average over the $M$ sampled configurations at that temperature. In the units of the main text, $k_{\rm B}=J=1$. Write the centered sample matrix as $X_{j\alpha}=s_j^{(\alpha)}-\bar s_j$ and denote the sample and equilibrium spin covariance matrices by
\begin{align}
 \widehat\Gamma &= M^{-1}XX^{\mathsf T},\label{eq:d_sample}\\
 \Gamma_{ij} &= \langle s_i s_j\rangle_T
             -\langle s_i\rangle_T\langle s_j\rangle_T .\label{eq:d_cov}
\end{align}
Site indices are $i,j$ and $\alpha$ labels a configuration. The measured weight of rank $k$ is the fraction of the total sample variance carried by the $k$th eigenvalue of $\widehat\Gamma$:
\begin{equation}\label{eq:d_weights}
 w_k^{\rm sample}=
 \frac{\lambda_k(\widehat\Gamma)}{\operatorname{tr}\widehat\Gamma}.
\end{equation}
The equilibrium weights obey the same formula with $\Gamma$ in place of $\widehat\Gamma$. Here $\lambda_k$ denotes an eigenvalue in descending order and $\operatorname{tr}$ denotes the trace.

Let $m=N^{-1}\sum_j s_j$ be the magnetization per spin of one configuration and let $\bm u=N^{-1/2}(1,\ldots,1)^{\mathsf T}$ be the uniform unit vector. Since $\bm u^{\mathsf T}\bm s=\sqrt N\,m$, its projected variance is
\begin{equation}\label{eq:d_proj}
 \bm u^{\mathsf T}\Gamma\bm u=N\big(\langle m^2\rangle_T-\langle m\rangle_T^2\big).
\end{equation}
In the finite zero-field equilibrium ensemble, global spin reversal gives $\langle s_j\rangle_T=0$ at every site. Each diagonal covariance is then $\langle s_j^2\rangle_T=1$, so $\operatorname{tr}\Gamma=N$. The fraction of variance along $\bm u$ is therefore $\langle m^2\rangle_T$.

It remains to identify the rank of this direction. Translation invariance makes the row sum $\sum_j\Gamma_{ij}$ independent of $i$, so $\bm u$ is an eigenvector. The row sum equals $\bm u^{\mathsf T}\Gamma\bm u$. Moreover, the ferromagnetic zero-field pair correlations are nonnegative~\cite{Griffiths1967I}. For any eigenvector $\bm v$, choose $p$ such that $|v_p|$ is maximal. Its eigenvalue $\lambda$ satisfies
\begin{equation}\label{eq:d_bound}
 |\lambda|\,|v_p|
 =\left|\sum_j\Gamma_{pj}v_j\right|
 \le |v_p|\sum_j\Gamma_{pj}.
\end{equation}
The uniform vector attains this upper bound. Equations~\eqref{eq:d_cov}--\eqref{eq:d_bound} consequently give the equilibrium identity
\begin{equation}\label{eq:d_uniform}
 w_1(T)=\frac{\lambda_1(\Gamma)}{\operatorname{tr}\Gamma}
       =\langle m^2\rangle_T .
\end{equation}
For a finite sample the fraction along the fixed vector $\bm u$ is instead
\begin{equation}\label{eq:d_sample_share}
 \frac{\bm u^{\mathsf T}\widehat\Gamma\bm u}{\operatorname{tr}\widehat\Gamma}
 =\frac{N(\overline{m^2}-\bar m^2)}{N-\sum_j\bar s_j^2}.
\end{equation}
This fraction equals the largest sample weight when $\bm u$ lies in the leading sample eigenspace. Equation~\eqref{eq:d_uniform} identifies the equilibrium mode; Eq.~\eqref{eq:d_weights} specifies the estimator used for the measured response.

\subsection*{From adjacent spectra to a temperature derivative}
For two spectra of equal length $R$, let $h_i=T_{i+1}-T_i>0$ and $\Delta w_k=w_k(T_{i+1})-w_k(T_i)$. Each weight has mass $1/R$ on the weight axis. Matching equal ranks gives the one-dimensional Wasserstein distance, and division by $h_i$ gives the response $v_W$ of the main text:
\begin{equation}\label{eq:d_transport}
 Rv_W(T_i)=\frac{1}{h_i}\sum_{k=1}^{R}|\Delta w_k|.
\end{equation}
If $\Delta w_1<0$ and all other increments are nonnegative, normalization gives $\sum_{k=2}^R\Delta w_k=-\Delta w_1$. Thus, exactly for that interval,
\begin{equation}\label{eq:d_single}
 Rv_W(T_i)=-2\,\Delta w_1/h_i .
\end{equation}
This identity holds for sample spectra as well. Applying it to the full equilibrium spectrum of the square lattice and substituting Eq.~\eqref{eq:d_uniform} gives
\begin{equation}\label{eq:d_secant}
 Rv_W(T_i)=-\frac{2}{h_i}
 \big[\langle m^2\rangle_{T_{i+1}}-\langle m^2\rangle_{T_i}\big].
\end{equation}
The sign condition concerns changes between the two endpoints.

\subsection*{Energy covariance and the product \texorpdfstring{\(2Q c_V\)}{2Q cV}}
Let $E(\bm s)$ be the total energy of one configuration, $\beta=1/T$ the inverse temperature, and $Z=\sum_{\bm s}\exp[-\beta E(\bm s)]$ the partition function. For an observable $O(\bm s)$ with no explicit temperature dependence, differentiation of its canonical average gives
\begin{align}
 \frac{\partial\langle O\rangle_T}{\partial\beta}
 &=\frac{\partial}{\partial\beta}
   \left[\frac{1}{Z}\sum_{\bm s}O(\bm s)e^{-\beta E(\bm s)}\right]\notag\\
 &=-\langle OE\rangle_T+\langle O\rangle_T\langle E\rangle_T .
 \label{eq:d_beta}
\end{align}
Here the first term comes from differentiating the Boltzmann weight; the second comes from $\partial_\beta Z=-Z\langle E\rangle_T$. Define $\operatorname{Cov}_T(A,B)=\langle AB\rangle_T-\langle A\rangle_T\langle B\rangle_T$ and $\operatorname{Var}_T(A)=\operatorname{Cov}_T(A,A)$. Since $d\beta/dT=-1/T^2$, choosing $O=m^2$ and $O=E/N$ in turn gives
\begin{align}
 \frac{d\langle m^2\rangle_T}{dT}&=\frac{\operatorname{Cov}_T(m^2,E)}{T^2},
 \label{eq:d_mderiv}\\
 c_V(T)\equiv\frac{de}{dT}&=\frac{\operatorname{Var}_T(E)}{NT^2},
 \qquad e(T)=\langle E\rangle_T/N .
 \label{eq:d_cv}
\end{align}
The lower-case $e$ and $c_V$ are the mean energy and the specific heat \emph{per spin}; the covariance and variance use the \emph{total} configuration energy $E$. Where $c_V>0$, the mean energy per spin can be used as a local temperature coordinate. Define $Q$ as the decrease in the magnetization second moment per unit increase in $e$. Taking the ratio of the two derivatives gives
\begin{equation}\label{eq:d_Q}
 Q(T)\equiv-\frac{d\langle m^2\rangle_T}{de}
 =-\frac{d\langle m^2\rangle_T/dT}{de/dT}
 =-N\frac{\operatorname{Cov}_T(m^2,E)}{\operatorname{Var}_T(E)} .
\end{equation}
Thus $Q c_V=-d\langle m^2\rangle_T/dT$. Integrating between the measured temperatures in Eq.~\eqref{eq:d_secant} yields the exact equilibrium interval relation under the stated sign condition:
\begin{equation}\label{eq:d_int}
 Rv_W(T_i)=\frac{2}{h_i}\int_{T_i}^{T_{i+1}}Q(t)c_V(t)\,dt .
\end{equation}
If the product varies little across this interval, its left-endpoint value gives
\begin{equation}\label{eq:d_product}
 \boxed{Rv_W(T_i)\simeq 2 Q(T_i)c_V(T_i).}
\end{equation}
Only this last replacement of an interval average by a point value uses the small temperature spacing. Sampling fluctuations in the estimated leading weight are a separate source of discrepancy.

\subsection*{When do the peaks lie close together?}
Let $T_p$ be an interior maximum of $c_V$, with $c_V(T_p)>0$. Differentiating the product at this temperature gives
\begin{equation}\label{eq:d_peak_slope}
 \left.\frac{d(Qc_V)}{dT}\right|_{T_p}=Q'(T_p)c_V(T_p).
\end{equation}
A positive, constant $Q$ preserves the specific-heat peak exactly in the pointwise product. More generally, let $\mathcal I$ be a neighborhood of $T_p$. If $Q$ is positive on the range of comparison, a sufficient condition for the maximum of the product to remain inside $\mathcal I$ is
\begin{equation}\label{eq:d_peak_condition}
 \frac{c_V(T)}{c_V(T_p)}<\frac{Q(T_p)}{Q(T)}
 \qquad\text{for all } T\notin\mathcal I .
\end{equation}
In physical terms, the decrease in specific heat away from the peak must outweigh any increase in $Q$. A positive $Q$ that changes slowly across a pronounced peak therefore preserves its location approximately. A shallow peak is more sensitive to the same variation in $Q$. Comparing this product maximum with $T_W$ also requires the leading-loss condition in the peak region and a temperature grid fine enough to resolve it.

\begin{figure}[!htb]
\centering
\includegraphics[width=.96\linewidth]{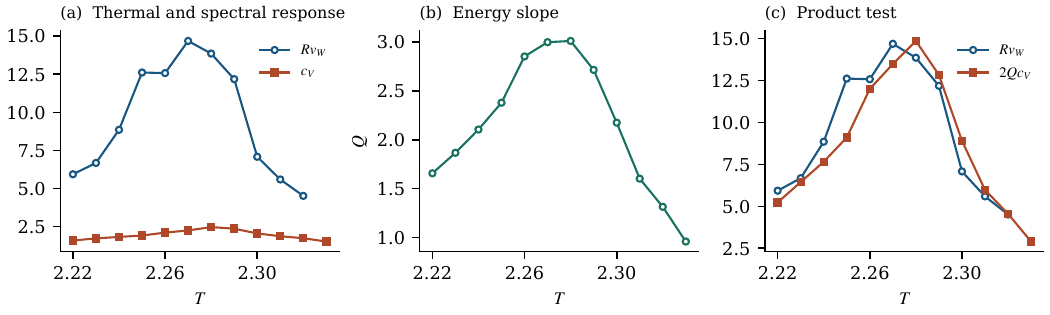}
\caption{Square-lattice Ising model, $L=100$. (a) Specific heat per spin and rescaled Wasserstein response. (b) Energy slope $Q$ from Eq.~\eqref{eq:d_Q}. (c) Product $2Qc_V$ and spectral response on the same scale. The spectral response is placed at the lower endpoint of each interval of width $0.010$.}\label{fig:cvq}
\end{figure}

Figure~\ref{fig:cvq} tests the relation on a square Ising lattice. We evaluate $2Qc_V$ from energy and magnetization measured at the same temperature and obtain $Rv_W$ from adjacent spectra. The comparison involves no amplitude fit. Between $T=2.270$ and $2.280$, $Q$ changes from $3.000$ to $3.012$. Both $c_V$ and $2Qc_V$ reach their sampled maxima at $2.280$, the upper endpoint of the maximum-response interval $[2.270,2.280]$.

\section*{II. Application of the spectral-weight analysis to the Ising model on random regular networks}

We study the Ising model on the five random regular graphs used in Fig.~\ifcsname r@fig:net\endcsname\ref{fig:net}\else 5\fi(b) of the main text. Each graph has $10\,000$ vertices and degree four. For each graph, $5000$ configurations were recorded at each temperature from $2.800$ to $2.915$ in increments of $0.005$. Equilibration comprised $400\,000$ Wolff cluster updates, and successive configurations were separated by $300$ cluster updates. Figures~\ref{sm:land}--\ref{sm:thermo} show the realization with $T_W=2.840$ and $T_\times=2.885$ (Table~\ref{sm:markers}).

\subsection*{Distribution of weights and maximum spectral response}
\begin{figure}[!htb]\centering
\includegraphics[width=.99\linewidth]{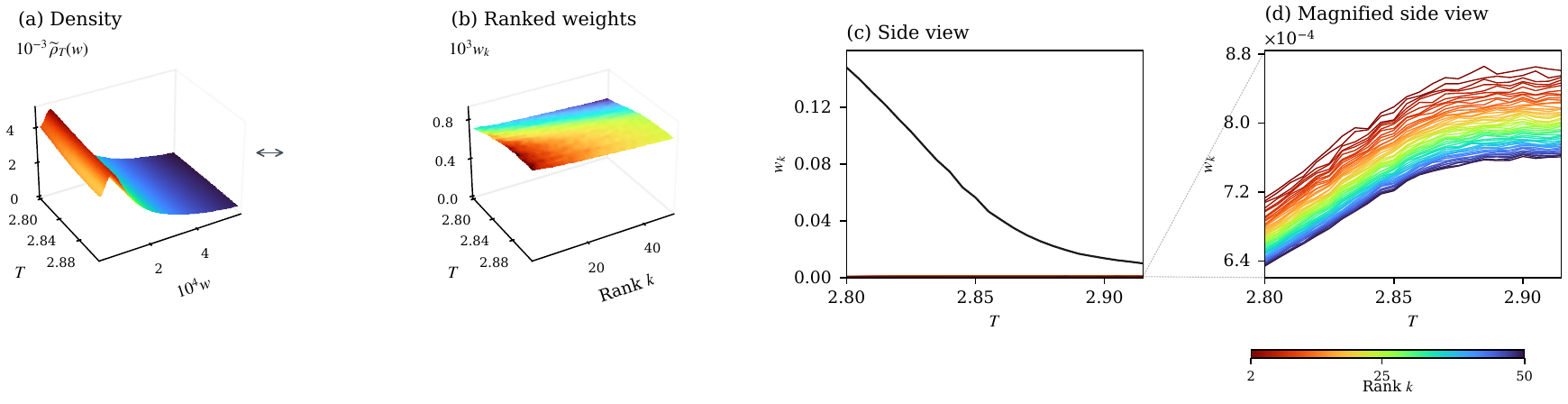}
\caption{Random regular Ising network. (a) Smoothed empirical spectral density in the small-weight region. (b) Ranked weights for $2\le k\le50$. (c) View along the rank axis, with $w_1(T)$ added in black. (d) Enlargement of the boxed region. The color scale in the side views identifies subleading ranks.}\label{sm:land}
\end{figure}

Figure~\ref{sm:land} compares the distribution of weight values with the evolution of individual ranks. From $T=2.800$ to $2.915$, the leading weight falls from $0.148$ to $0.010$, whereas $w_2$ rises from $7.13\times10^{-4}$ to $8.61\times10^{-4}$. The projection along the rank axis shows the decrease in $w_1$; the enlarged view resolves the smaller changes among the subleading weights. For the density surface in Fig.~\ref{sm:land}(a), we use the reflected Gaussian kernel of Appendix~B of the main text with bandwidth $b=2.60\times10^{-5}$.

\begin{figure}[!htb]\centering
\includegraphics[width=.71\linewidth]{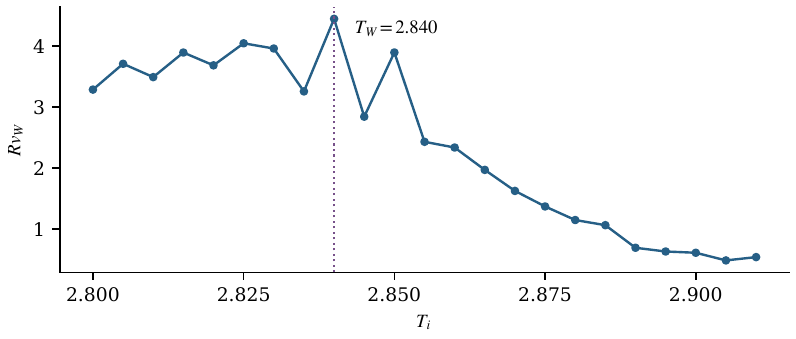}
\caption{Rescaled Wasserstein response from adjacent spectra. Points are plotted at interval left endpoints; the vertical line marks the maximum.}\label{sm:response}
\end{figure}

The interval response $Rv_W(T_i)=\sum_k|\Delta w_k|/(T_{i+1}-T_i)$ uses the full discrete spectrum. Its largest value in Fig.~\ref{sm:response} occurs on $[2.840,2.845]$, giving $T_W=2.840$. Subleading ranks carry no resolved loss on this interval.

\subsection*{Onset of competition}
\begin{figure}[!htb]\centering
\includegraphics[width=.81\linewidth]{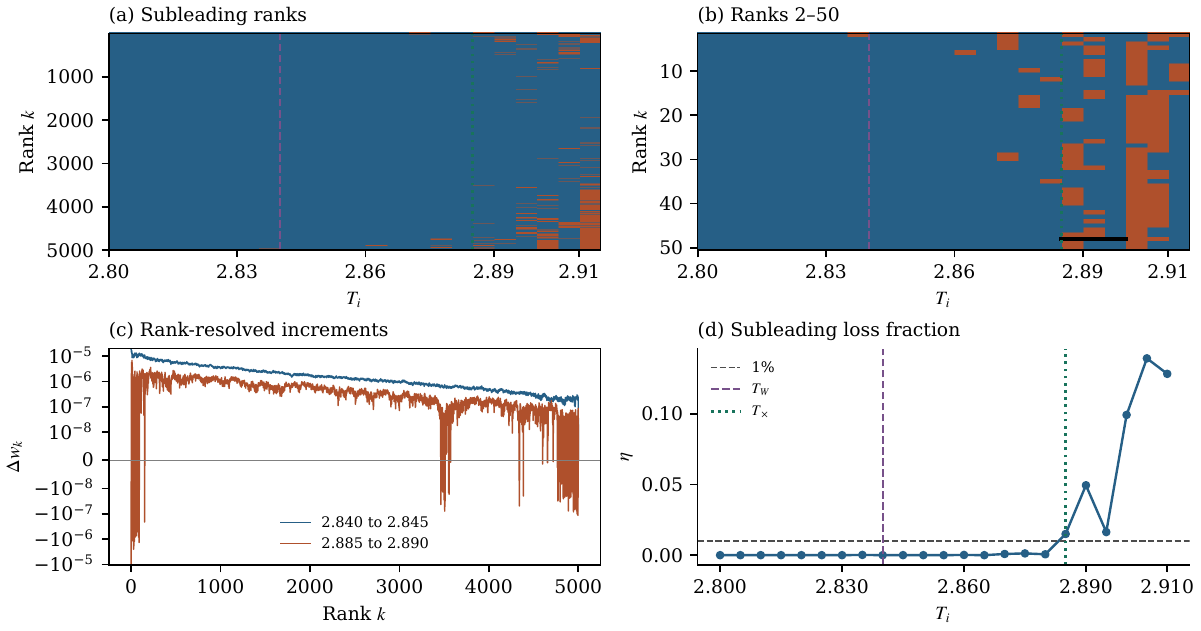}
\caption{(a) Signs of the subleading increments: blue denotes gains and orange denotes losses. (b) Ranks 2--50; the black bar marks the three qualifying intervals. (c) Subleading increments in the maximum-response interval and at the onset of persistent competition. (d) The share $\eta$ of total loss carried by subleading weights; the horizontal dashed line marks $1\%$. Vertical markers indicate $T_W$ and $T_\times$.}\label{sm:cross}
\end{figure}

Figure~\ref{sm:cross} distinguishes isolated losses from a persistent change in the subleading spectrum. On the three successive intervals starting at $2.885$, $2.890$, and $2.895$, gains and losses coexist among ranks $k\ge2$ and the subleading loss fractions are $1.50\%$, $4.94\%$, and $1.63\%$, respectively. This is the earliest such sequence in this realization: the main-text criterion gives $T_\times=2.885$ and $T_\times-T_W=0.045$.
\subsection*{Comparison with the thermodynamic peaks}
\begin{figure}[!htb]
\centering\includegraphics[width=.75\linewidth]{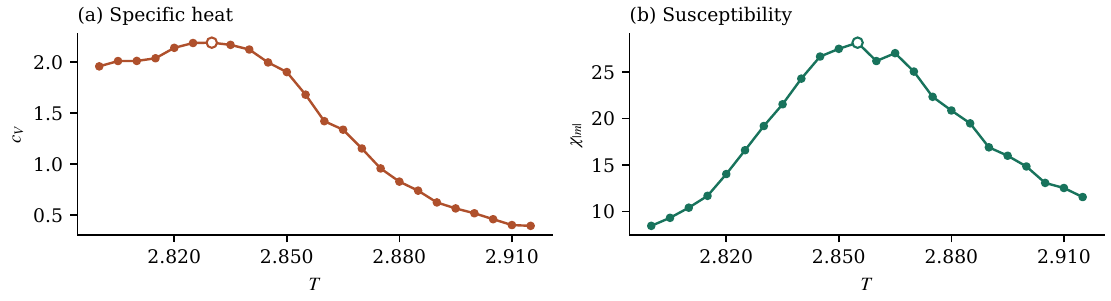}
\caption{(a) Specific heat per spin and (b) susceptibility from the absolute magnetization. Open symbols mark the sampled maxima.}\label{sm:thermo}
\end{figure}

For comparison, we evaluate the specific heat and the finite-system susceptibility formed from the absolute magnetization on the same configurations. With $E$ the total energy and $m$ the magnetization per spin,
\begin{equation}
 c_V(T)=\frac{\langle E^2\rangle_T-\langle E\rangle_T^2}{NT^2},
 \qquad
 \chi_{|m|}(T)=\frac{N}{T}\big(\langle m^2\rangle_T-\langle |m|\rangle_T^2\big).
\end{equation}
The sampled peaks in Fig.~\ref{sm:thermo} lie at $2.830$ for $c_V$ and $2.855$ for $\chi_{|m|}$. Both are evaluated at a single temperature, whereas each spectral marker labels the left endpoint of an interval.
Table~\ref{sm:markers} compares the five realizations at fixed $N$. The maximum-response marker ranges from $2.810$ to $2.840$, whereas persistent competition sets in between $2.885$ and $2.900$. The spectral markers are separated in all five cases, with within-realization differences of $0.045$--$0.090$. The susceptibility maximum lies below $T_\times$ on every graph. The largest separation, $0.090$, occurs for $T_W=2.810$ and $T_\times=2.900$.
\begin{table}[!htb]\centering
\caption{Thermodynamic peak temperatures and spectral markers on five degree-four random regular networks. Each difference is formed within the same realization.}\label{sm:markers}
\begin{ruledtabular}\begin{tabular}{crrrrr}
Realization & $T_{c_V}^{\rm peak}$ & $T_{\chi_{|m|}}^{\rm peak}$ & $T_W$ & $T_\times$ & $T_\times-T_W$\\\hline
11 & 2.830 & 2.855 & 2.840 & 2.885 & 0.045\\
12 & 2.830 & 2.855 & 2.835 & 2.885 & 0.050\\
13 & 2.830 & 2.855 & 2.830 & 2.890 & 0.060\\
14 & 2.835 & 2.855 & 2.840 & 2.890 & 0.050\\
15 & 2.835 & 2.860 & 2.810 & 2.900 & 0.090\\
\end{tabular}\end{ruledtabular}
\end{table}

\definecolor{modeblue}{HTML}{487CB7}
\definecolor{modeorange}{HTML}{C98234}
\definecolor{modegray}{HTML}{64748B}

\section*{III. Construction and spectral decomposition of ensemble matrices}

\subsection*{A. Local-state representations and construction principles}

Eigen microstate analysis begins with sampled configurations of a physical system. The spectral decomposition of their ensemble matrix yields the statistical weights of the modes in the sampled ensemble.

For the Ising model, each spin has a natural scalar representation, $s_i=\pm1$. The two signs specify opposite spin orientations, and the product of two spins distinguishes parallel from antiparallel orientations. Listing the spins in a fixed site order gives one column per configuration; placing these columns side by side gives the ensemble matrix~\cite{Hu2019}.

In more general systems, the numbers used to store local states in simulations do not necessarily reflect their physical relations. Construction of the ensemble matrix therefore requires a choice of local-state representation as well as an arrangement of sampled configurations. This choice depends on the properties and symmetries of the model and on the physical question.

No single matrix construction serves every model and every research objective. Three principles guide the choice.

\noindent\textbf{(1) Physical relevance.}
Choose local variables that describe the quantity or process under study. A direction vector describes spin orientation; the phase of each oscillator relative to the collective phase describes synchronization relative to the group.

\noindent\textbf{(2) Physical relations and symmetries.}
The representation should preserve the geometry and symmetries relevant to the analysis without introducing distinctions absent from the model. For example, Potts colors can be represented by equidistant vectors, whereas the inner product of two planar spin vectors measures their relative orientation.

\noindent\textbf{(3) Consistency across configurations.}
Use the same ordering of local degrees of freedom, state representation, and reference-frame rule across configurations, so corresponding matrix entries have the same physical meaning. Keep these rules fixed when comparing temperatures, couplings, or other control parameters.

These principles guide the choice of a representation rather than prescribe a unique one. The following examples illustrate their use in the eight-state Potts, XY, and Kuramoto models.

\subsection*{B. Ensemble matrices for different physical models}

Consider $N$ local degrees of freedom and $M$ sampled configurations. The vector representing local state $i$ in configuration $\alpha$ is
\[
\bm{x}_i^{(\alpha)}\in\mathbb{R}^{d},
\]
where $d$ is the dimension of the local representation. The ensemble matrix is
\[
S=
\begin{pmatrix}
\bm{x}_1^{(1)}&\bm{x}_1^{(2)}&\cdots&\bm{x}_1^{(M)}\\
\bm{x}_2^{(1)}&\bm{x}_2^{(2)}&\cdots&\bm{x}_2^{(M)}\\
\vdots&\vdots&\ddots&\vdots\\
\bm{x}_N^{(1)}&\bm{x}_N^{(2)}&\cdots&\bm{x}_N^{(M)}
\end{pmatrix}
\in\mathbb{R}^{dN\times M}.
\]
The matrix has the same block structure in each model; what changes is the representation of the local state.

\subsubsection*{1. Potts model: Permutation symmetry of discrete states}

In the standard $q$-state Potts model, a local state is given by a color label $a\in\{1,\ldots,q\}$. The interaction depends on whether neighboring sites have the same color, not on the numerical values of the labels~\cite{Wu1982}.

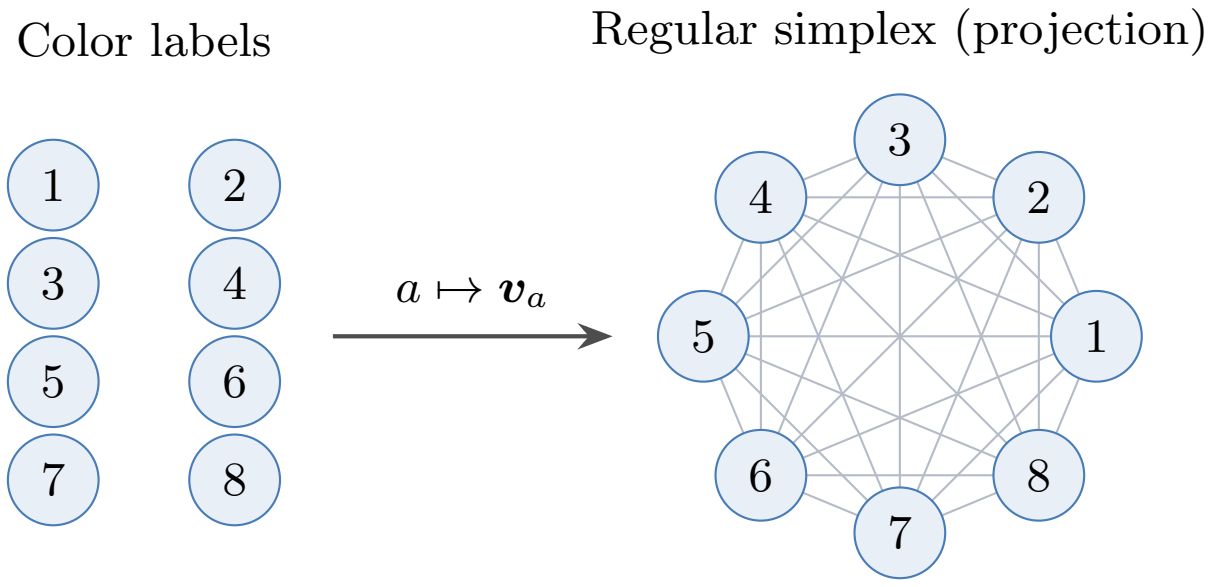
\begin{figure}[htbp]
\centering
\begin{tikzpicture}[x=1cm,y=1cm,>=Stealth,font=\small]
\foreach \a [count=\j from 0] in {1,2,3,4,5,6,7,8}{
  \pgfmathsetmacro{\xx}{-0.6+1.2*mod(\j,2)}
  \pgfmathsetmacro{\yy}{1.35-0.65*floor(\j/2)}
  \node[circle,draw=modeblue,fill=modeblue!12,minimum size=6mm,inner sep=0pt] at (\xx,\yy) {\a};
}
\draw[->,thick,black!70] (1.25,0.35)--(3.1,0.35)
  node[midway,above=2pt,text=black] {$a\mapsto\bm{v}_a$};
\foreach \i in {0,...,7}{\coordinate (P\i) at ({5+1.3*cos(45*\i)},{0.35+1.3*sin(45*\i)});}
\foreach \i in {0,...,7}{\foreach \j in {0,...,7}{\ifnum\i<\j\draw[modegray!48] (P\i)--(P\j);\fi}}
\foreach \i [count=\a from 1] in {0,...,7}{\node[circle,draw=modeblue,fill=modeblue!12,minimum size=6mm,inner sep=0pt] at (P\i) {\a};}
\node[anchor=south,inner sep=0pt] at (0,2.20) {Color labels};
\node[anchor=south,inner sep=0pt] at (5,2.20) {Regular simplex (projection)};
\end{tikzpicture}
\caption{Regular simplex representation of Potts colors. The eight vertices lie in a seven-dimensional subspace. The drawing on the right is schematic and does not preserve the equal distances between vertices.}\label{sm:matrix:fig:simplex}
\end{figure}

An equidistant vector representation preserves color permutation symmetry in the spectrum. One construction maps the colors to the vertices of a regular simplex:
\begin{equation}
\bm{v}_a=
\sqrt{\frac{q}{q-1}}
\left(
\bm{e}_a-\frac{\bm{1}_q}{q}
\right),
\qquad a=1,\ldots,q.
\label{sm:matrix:eq:simplex}
\end{equation}
Here $\bm{e}_a$ is the $a$th standard basis vector and $\bm{1}_q$ is the $q$-dimensional vector of ones. The vectors satisfy
\[
\bm{v}_a^{\mathsf T}\bm{v}_b
=
\frac{q\delta_{ab}-1}{q-1}.
\]
For $q=8$, the inner product is $1$ for equal colors and $-1/7$ for any two distinct colors [Fig.~\ref{sm:matrix:fig:simplex}].

Let $c_i^{(\alpha)}$ be the color at site $i$ in sampled configuration $\alpha$. The ensemble matrix is
\begin{equation}
S_{\mathrm P}
=
\left[
\bm{v}_{c_i^{(\alpha)}}
\right]_{\substack{i=1,\ldots,N\\ \alpha=1,\ldots,M}}
\in\mathbb{R}^{qN\times M}.
\label{sm:matrix:eq:potts}
\end{equation}
The brackets denote row blocks indexed by site $i$ and columns indexed by configuration $\alpha$; each local vector occupies $q$ rows.

Applying the same color permutation to every configuration amounts to an orthogonal row transformation, leaving the singular values unchanged. The vector representation thus makes the spectrum invariant under relabeling and respects the physical equivalence of the discrete states.

\subsubsection*{2. XY model: Geometry of continuous orientations}

\begin{figure}[htbp]
\centering
\begin{tikzpicture}[scale=1.05,>=Stealth,font=\small]
\foreach \xx/\aa/\bb/\lab/\val in {0/0/0/Parallel/1,3.3/30/120/Perpendicular/0,6.6/0/180/Antiparallel/-1}{
\begin{scope}[shift={(\xx,0)}]
\draw[modegray!25] (0,0) circle (0.85);
\draw[modegray!25] (-1,0)--(1,0) (0,-1)--(0,1);
\draw[->,very thick,modeblue] (0,0)--(\aa:0.85);
\draw[->,thick,modeorange] (0,0)--(\bb:{ifthenelse(\aa==\bb,0.56,0.85)});
\node at (0,-1.25) {\lab};
\node at (0,-1.7) {Inner product $=\val$};
\end{scope}}
\end{tikzpicture}
\caption{Vector representation of planar spins and the corresponding inner products.}\label{sm:matrix:fig:spins}
\end{figure}
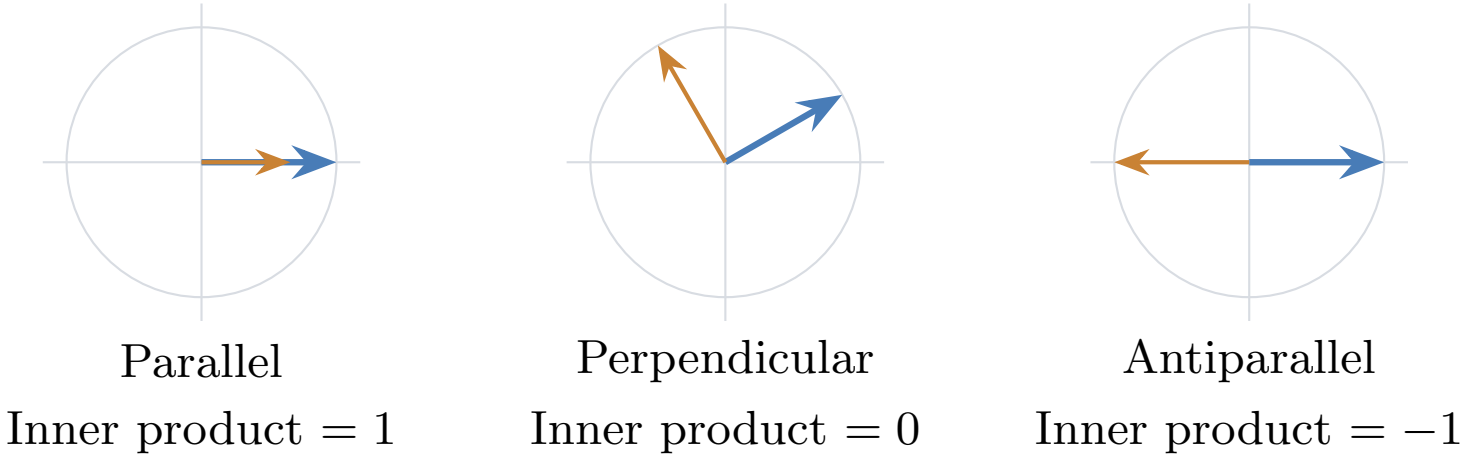

In the XY model, a planar angle $\theta$ specifies the local spin. To capture the $2\pi$ periodicity, one can represent the spin by a two-dimensional unit vector~\cite{Hu2017}:
\[
\bm{x}(\theta)=
\begin{pmatrix}
\cos\theta\\
\sin\theta
\end{pmatrix}.
\]
The inner product of two local spin vectors is
\begin{equation}
\bm{x}(\theta)^{\mathsf T}\bm{x}(\theta')
=
\cos(\theta-\theta'),
\label{sm:matrix:eq:xy-overlap}
\end{equation}
which directly measures their relative orientation [Fig.~\ref{sm:matrix:fig:spins}].

With $\theta_i^{(\alpha)}$ denoting the spin angle at site $i$ in configuration $\alpha$, the ensemble matrix is
\begin{equation}
S_{\mathrm{XY}}
=
\left[
\bm{x}\!\left(\theta_i^{(\alpha)}\right)
\right]_{\substack{i=1,\ldots,N\\ \alpha=1,\ldots,M}}
\in\mathbb{R}^{2N\times M}.
\label{sm:matrix:eq:xy}
\end{equation}
In a fixed reference frame, this representation retains the relative orientations of the local spins and changes in the overall orientation between configurations. Unlike the equidistant Potts representation, it uses the continuous geometry of the local spin states.

\subsubsection*{3. Kuramoto model: Choice of reference frame}

The instantaneous phase of each Kuramoto oscillator can also be written as a two-dimensional unit vector. When the quantity of interest is synchronization relative to the group rather than overall phase evolution, one can work in a frame that follows the collective phase.

Wang \textit{et al.} sampled the Kuramoto system over time at fixed coupling and constructed eigen microstates from deviations of oscillator phases from the instantaneous collective phase~\cite{WangKuramoto2025}. At sampling time $t_\alpha$, the collective order parameter and the relative phase are defined by
\begin{equation}
\begin{aligned}
r_\alpha e^{\mathrm{i}\Psi_\alpha}
&=\frac{1}{N}\sum_{j=1}^{N}
e^{\mathrm{i}\theta_j(t_\alpha)},\\
\phi_i^{(\alpha)}
&=\theta_i(t_\alpha)-\Psi_\alpha,
\end{aligned}
\label{sm:matrix:eq:order}
\end{equation}
where $r_\alpha$ and $\Psi_\alpha$ are the amplitude and phase of the collective order parameter, respectively, with $r_\alpha>0$.

The local-state vector is
\[
\bm{x}_i^{(\alpha)}
=
\begin{pmatrix}
\cos\phi_i^{(\alpha)}\\
\sin\phi_i^{(\alpha)}
\end{pmatrix},
\]
and the ensemble matrix is
\begin{equation}
S_{\mathrm K}
=
\left[
\bm{x}_i^{(\alpha)}
\right]_{\substack{i=1,\ldots,N\\ \alpha=1,\ldots,M}}
\in\mathbb{R}^{2N\times M},
\qquad
\bm{x}_i^{(\alpha)}
=
\begin{pmatrix}
\cos\phi_i^{(\alpha)}\\
\sin\phi_i^{(\alpha)}
\end{pmatrix}.
\label{sm:matrix:eq:kuramoto}
\end{equation}

\begin{figure}[htbp]
\centering
\begin{tikzpicture}[scale=1.08,>=Stealth,font=\small]
\foreach \xx/\offset/\lab in {0/55/Fixed frame,5.5/0/Collective-phase frame}{
\begin{scope}[shift={(\xx,0)}]
\node at (0,1.65) {\lab};
\draw[modegray!25] (0,0) circle (1.05);
\draw[modegray!25] (-1.2,0)--(1.2,0) (0,-1.2)--(0,1.2);
\foreach \a in {-38,-20,4,17,35}{\draw[modeblue,thick,->] (0,0)--({\a+\offset}:0.95);}
\draw[modeorange,very thick,->] (0,0)--(\offset:1.25);
\end{scope}}
\draw[->,thick,modegray] (1.5,0)--(4,0) node[midway,above]{Subtract $\Psi$};
\node[modeorange] at (0.9,1.2) {$\Psi$};
\node at (0,-1.5) {Absolute phases};
\node at (5.5,-1.5) {Relative phases};
\end{tikzpicture}
\caption{Fixed and collective-phase reference frames. Blue arrows indicate oscillator phases, and the orange arrow indicates the collective phase.}\label{sm:matrix:fig:phases}
\end{figure}
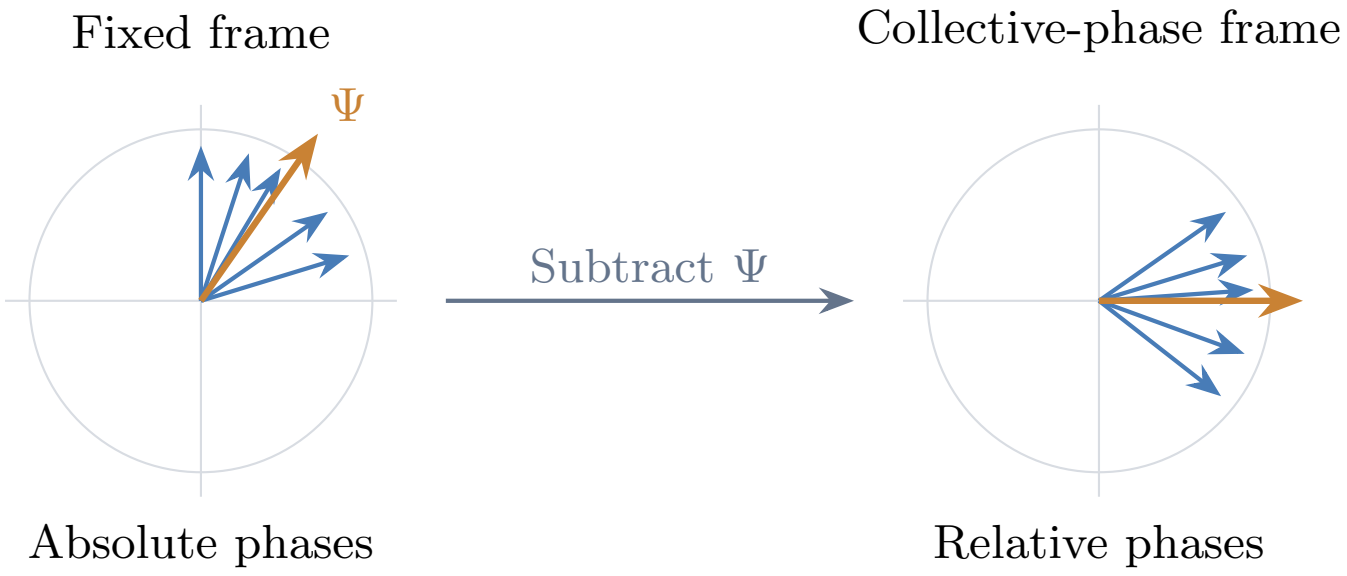

A common phase shift of all oscillators in one configuration shifts $\theta_i(t_\alpha)$ and $\Psi_\alpha$ by the same amount, leaving $\phi_i^{(\alpha)}$ unchanged. This representation removes the overall phase shift but retains the distribution of oscillator phases relative to the group [Fig.~\ref{sm:matrix:fig:phases}].

A fixed-frame representation is appropriate when the overall phase evolution is of interest. The collective-phase frame instead isolates relative synchronization. If $r_\alpha=0$, the instantaneous collective phase is not defined and a separate rule for choosing the frame is needed. Thus different observables can lead to different ensemble matrices even within the same model.

\subsection*{C. Uncentered second moments and centered covariances}

After choosing the local-state representation and forming the ensemble matrix, one can center the sampled configurations depending on the statistical quantity of interest.

Let
\[
S\in\mathbb{R}^{D\times M},
\]
where $D$ is the dimension of the configuration vector and $M$ is the number of sampled configurations. The sample mean vector is
\[
\bar{\bm{s}}=\frac{1}{M}S\bm{1}_M,
\]
where $\bm{1}_M$ is the $M$-dimensional vector of ones. The centered fluctuation matrix is
\begin{equation}
X=S-\bar{\bm{s}}\bm{1}_M^{\mathsf T}.
\label{sm:matrix:eq:center}
\end{equation}
Centering subtracts the sample mean of each component after the local-state representation has been chosen. It is distinct from choosing the coordinates of the local-state representation.

For the Potts simplex representation in Eq.~\eqref{sm:matrix:eq:simplex}, the centered entries are
\begin{equation}
X_{(i-1)q+a,\alpha}
=
\sqrt{\frac{q}{q-1}}
\left[
\delta_{a,c_i^{(\alpha)}}-\widehat p_i(a)
\right],
\label{sm:matrix:eq:color-frequency}
\end{equation}
where
\[
\widehat p_i(a)
=
\frac{1}{M}\sum_{\alpha=1}^{M}
\delta_{a,c_i^{(\alpha)}}
\]
is the empirical frequency of color $a$ at site $i$ in the sampled ensemble.

The term $1/q$ in Eq.~\eqref{sm:matrix:eq:simplex} is fixed by the geometry of the color representation and is independent of the sample. In contrast, $\widehat p_i(a)$ in Eq.~\eqref{sm:matrix:eq:color-frequency} is determined by the sampled configurations. The former specifies the representation; the latter defines fluctuations about the sample mean.

Using
\[
S=X+\bar{\bm{s}}\bm{1}_M^{\mathsf T},
\qquad
X\bm{1}_M=0,
\]
gives the exact decomposition
\begin{equation}
\frac{1}{M}SS^{\mathsf T}
=
\frac{1}{M}XX^{\mathsf T}
+
\bar{\bm{s}}\bar{\bm{s}}^{\mathsf T}.
\label{sm:matrix:eq:moment}
\end{equation}
Equation~\eqref{sm:matrix:eq:moment} separates the uncentered second moment into the centered covariance and the outer product of the mean configuration.

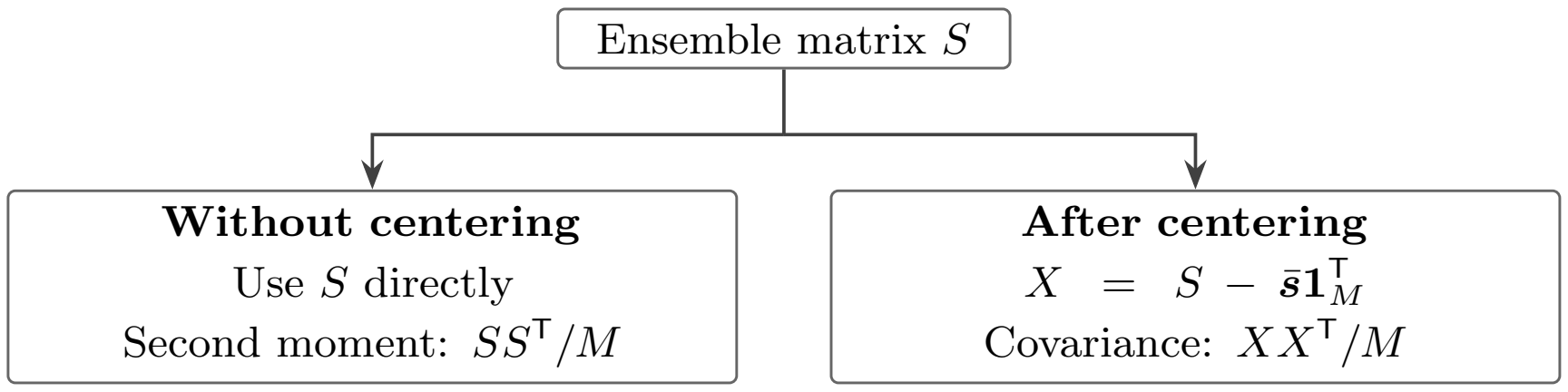
\begin{figure}[htbp]
\centering
\begin{tikzpicture}[font=\small,>=Stealth,
  box/.style={draw=black!60,rounded corners=1.5pt,align=center,line width=.55pt},
  branch/.style={box,text width=51mm,minimum height=14mm,inner sep=3pt}]
\node[box,inner xsep=8pt,inner ysep=3pt] (s) {Ensemble matrix $S$};
\node[branch,anchor=north] (a) at (-30mm,-11mm)
  {\textbf{Without centering}\\[2pt]
   Use $S$ directly\\[2pt]
   Second moment: $SS^{\mathsf T}/M$};
\node[branch,anchor=north] (b) at (30mm,-11mm)
  {\textbf{After centering}\\[2pt]
   $X=S-\bar{\bm{s}}\bm{1}_M^{\mathsf T}$\\[2pt]
   Covariance: $XX^{\mathsf T}/M$};
\coordinate (fork) at (0,-7mm);
\draw[black!75,line width=.7pt] (s.south)--(fork);
\foreach \target in {a,b}
  \draw[black!75,line width=.7pt,->] (fork)-|(\target.north);
\end{tikzpicture}
\caption{Second moment and covariance of the sampled configurations. The uncentered second moment includes the contribution $\bar{\bm{s}}\bar{\bm{s}}^{\mathsf T}$ of the mean configuration; the centered covariance describes fluctuations about that mean [Eq.~\eqref{sm:matrix:eq:moment}].}\label{sm:matrix:fig:moments}
\end{figure}

Decomposing $S$ and $X$ therefore probes different statistical quantities [Fig.~\ref{sm:matrix:fig:moments}].

For either $B=S$ or $B=X$, the singular value decomposition gives
\begin{equation}
B=U\Sigma V^{\mathsf T},
\qquad
B^{\mathsf T}B\bm{v}_k
=
\sigma_k^2\bm{v}_k.
\label{sm:matrix:eq:svd}
\end{equation}
For a nonzero matrix $B$, the normalized spectral weights are
\begin{equation}
w_k(B)
=
\frac{\sigma_k^2}{\displaystyle\sum_j\sigma_j^2}
=
\frac{\lambda_k(B^{\mathsf T}B)}
{\operatorname{tr}(B^{\mathsf T}B)}.
\label{sm:matrix:eq:weights}
\end{equation}

For the centered case, define the projection matrix
\[
P=I_M-\frac{\bm{1}_M\bm{1}_M^{\mathsf T}}{M},
\]
to obtain
\begin{equation}
X=SP,
\qquad
X^{\mathsf T}X=P(S^{\mathsf T}S)P.
\label{sm:matrix:eq:projection}
\end{equation}

Thus $w_k(S)$ measures the share of total squared amplitude carried by each mode, whereas $w_k(X)$ measures the share of total fluctuation variance.

The uncentered matrix is appropriate when the mean configuration and its statistical contribution are of interest. The centered matrix isolates the structure of fluctuations about that mean and the reorganization of their spectral weights. The two decompositions address different statistical questions.

The construction and decomposition of an ensemble matrix depend on the model and the observable. The physical properties of the system and the aim of the analysis inform the choice of local-state representation, the choice of reference frame, and whether to center the data. The principles and examples above guide the application of eigen microstate analysis across models rather than prescribing a single construction.

\ifdefined\CombinedEdition
  \begingroup
  \let\SupplementBibLabel\label
  \def\label#1{\SupplementBibLabel{supp-bib:#1}}
  \endgroup
\else
  \bibliography{references.bib}
\fi

\ifdefined\CombinedEdition\expandafter \fi

\end{document}